%% file: main.tex
\documentclass[twocolumn]{aastex701}

\usepackage{amsmath}
\usepackage{booktabs}
\usepackage{listings}

\graphicspath{{figures/}}

\newcommand{\gaia}{Gaia}
\newcommand{\nueff}{\ensuremath{\nu_{\mathrm{eff}}}}
\newcommand{\nuref}{\ensuremath{\nu_{\mathrm{ref}}}}
\newcommand{\bprp}{\ensuremath{G_{\mathrm{BP}}-G_{\mathrm{RP}}}}
\newcommand{\mg}{\ensuremath{M_G}}
\newcommand{\gof}{\ensuremath{\mathrm{gof}}}
\newcommand{\tuwe}{\ensuremath{\mathrm{tuwe}}}
\newcommand{\ruwe}{\ensuremath{\mathrm{ruwe}}}
\newcommand{\uas}{\ensuremath{\mu\mathrm{as}}}
\newcommand{\mas}{\ensuremath{\mathrm{mas}}}
\newcommand{\ums}{\ensuremath{\mu\mathrm{m}^{-1}}}
\newcommand{\obmt}{\ensuremath{\mathrm{OBMT}}}
\newcommand{\fovone}{\ensuremath{\mathrm{FoV1}}}
\newcommand{\fovtwo}{\ensuremath{\mathrm{FoV2}}}

\newcommand{\ipdmp}{\texttt{ipd\_\allowbreak frac\_\allowbreak multi\_\allowbreak peak}}
\newcommand{\repourl}{\href{https://github.com/seasuf/gaia-dr4-chromaticity}{\texttt{https://\allowbreak github.com/\allowbreak seasuf/\allowbreak gaia-\allowbreak dr4-\allowbreak chromaticity}}}
\newcommand{\softwarezenodo}{\href{https://doi.org/10.5281/zenodo.25924359}{\texttt{10.5281/\allowbreak zenodo.\allowbreak 25924359}}}
\newcommand{\catalogzenodo}{\href{https://doi.org/10.5281/zenodo.25927426}{\texttt{10.5281/\allowbreak zenodo.\allowbreak 25927426}}}

\makeatletter
\def\NAT@strip@lead#1\@nil{\ignorespaces #1}
\renewcommand{\NAT@nmfmt}[1]{\expandafter\NAT@strip@lead#1\@nil}
\makeatother

\newcommand{\tnm}[1]{\textsuperscript{\textit{#1}}}
\newcommand{\tabnotes}[2]{%
  \par\vspace{3pt}\noindent
  \begin{minipage}{#1}
    \scriptsize\raggedright #2
  \end{minipage}%
}

\shorttitle{Gaia DR4 Chromaticity Templates}
\shortauthors{Wu, Li, \& Liu}

\begin{document}

\title{Empirical Chromaticity Templates for \gaia\ DR4 Epoch Astrometry: Calibration, Binary-Orbit Validation, and Software}

\author[orcid=0000-0002-3616-9268,gname=You,sname=Wu]{You Wu}
\affiliation{Key Laboratory of Space Astronomy and Technology, National Astronomical Observatories, Chinese Academy of Sciences, Beijing 100101, PR China}
\email[show]{wuyou@nao.cas.cn}

\author[orcid=0000-0002-2577-1990,gname=Jiao,sname=Li]{Jiao Li}
\affiliation{Yunnan Observatories, Chinese Academy of Sciences, Kunming 650216, PR China}
\affiliation{International Centre of Supernovae (ICESUN), Yunnan Key Laboratory of Supernova Research, Kunming 650216, PR China}
\affiliation{Key Laboratory for the Structure and Evolution of Celestial Objects, Chinese Academy of Sciences, Kunming 650216, PR China}
\email{lijiao@ynao.ac.cn}

\author[orcid=0000-0002-1802-6917,gname=Chao,sname=Liu]{Chao Liu}
\affiliation{Key Laboratory of Space Astronomy and Technology, National Astronomical Observatories, Chinese Academy of Sciences, Beijing 100101, PR China}
\affiliation{School of Astronomy and Space Science, University of Chinese Academy of Sciences, Beijing 100049, PR China}
\affiliation{Institute for Frontiers in Astronomy and Astrophysics, Beijing Normal University, Beijing 102206, PR China}
\email[show]{liuchao@nao.cas.cn}

\correspondingauthor{You Wu, Chao Liu}

\begin{abstract}
Residual chromaticity in \gaia\ DR4 epoch astrometry can bias orbital parameters and inflate their uncertainties.
The difference in mean along-scan residuals between \gaia's two fields of view changes sign over time.
Across calibration intervals, the offsets for M~dwarfs and extreme-blue stars are strongly anticorrelated.
Within one interval, both can drift together by about $200\,\uas$.
Using $10{,}773$ single stars, we calibrated separate templates that vary with time, color, and focal-plane position.
They add no free parameters to orbital fits.
In the $1{,}654$-star spatial holdout sample, the median reduction in rms prediction error was $20.1\,\uas$ for M~dwarfs and $16.7\,\uas$ for extreme-blue stars.
Both gains were more than triple those from a static color term.
In five-fold cross-validation of $507$ binaries, the correction reduced rms prediction errors for $82\%$ of M-dwarf systems and $88\%$ of extreme-blue systems.
Full-series fits generally yielded lower goodness-of-fit statistics, less astrometric jitter, and smaller formal uncertainties in period, semimajor axis, and eccentricity.
We conducted blind period searches for $39{,}696$ injected orbits.
At a photocenter semimajor axis of $300\,\uas$, uncorrected fits recovered the period alone in about $98\%$ of trials.
With correction, the fraction recovering the period and meeting our fit-quality and significance criteria rose by $47$ percentage points for M~dwarfs and $35$ percentage points for extreme-blue stars.
Joint recovery remained difficult at $100$--$200\,\uas$.
Our open-source Python package \texttt{gaia\_chromaticity} corrects along-scan positions transit by transit.
Two catalogs list published DR4 orbits alongside uncorrected and corrected refits for $732$ binaries.
\end{abstract}


\input{sections/01_intro}
\input{sections/02_data_residuals}
\input{sections/03_templates}
\input{sections/04_validation}
\input{sections/05_software_products}
\input{sections/06_discussion_limits}
\input{sections/07_conclusions}

\begin{acknowledgments}
This work has made use of data from the European Space Agency (ESA) mission \gaia\ (\url{https://www.cosmos.esa.int/gaia}), processed by the \gaia\ Data Processing and Analysis Consortium (DPAC, \url{https://www.cosmos.esa.int/web/gaia/dpac/consortium}). Funding for the DPAC has been provided by national institutions, in particular the institutions participating in the \gaia\ Multilateral Agreement. This research has also made use of the VizieR catalog access tool, CDS, Strasbourg, France, and the ESA/\gaia/DPAC \texttt{gaiasupdate} package \citep{Gaiasupdate2026}. This work was completed in whole or in part during the Gaia DR4 Hackathon, organized by the National Astronomical Observatories of the Chinese Academy of Sciences (NAOC) and the AI-Boosted Astronomical Computation \& Discovery Community, held December 16--18, 2026, at the Cosmic Lounge Academic Bar in Beijing. Large language models from OpenAI and Google Gemini assisted with analysis scripting, code verification, numerical consistency checks, and English-language editing. All scientific results, data selections, figures, and conclusions were verified against primary \gaia\ DR4 data products and remain the sole responsibility of the authors.
\end{acknowledgments}

% ...

\facility{Gaia}

\software{\texttt{gaia\_\allowbreak chromaticity} (v2.0.0; \repourl; doi:\softwarezenodo), \texttt{kepmodel} (v1.0.9; \citealt{Delisle2022}), \texttt{gaiasupdate} (v1.1.2; \citealt{Gaiasupdate2026}), \texttt{nsstools-dr4} (v0.1.0), NumPy \citep{Harris2020}, SciPy \citep{Virtanen2020}, pandas \citep{McKinney2010}, Matplotlib \citep{Hunter2007}}

\onecolumngrid
\clearpage
\appendix
\setlength{\intextsep}{6pt plus 1pt minus 1pt}
\counterwithin{figure}{section}
\counterwithin{table}{section}
\renewcommand{\thefigure}{\thesection\arabic{figure}}
\renewcommand{\thetable}{\thesection\arabic{table}}
\renewcommand{\theHfigure}{app.\thesection.\arabic{figure}}
\renewcommand{\theHtable}{app.\thesection.\arabic{table}}
\input{sections/08_appendix}

\AddToHook{cmd/thebibliography/after}{\baselineskip=11pt plus .5pt}
\bibliography{refs}
\bibliographystyle{aasjournalv7}

\end{document}

%% file: sections/01_intro.tex
\section{Introduction}
\label{sec:intro}

\gaia\ Data Release~4 (DR4) provides 66~months of epoch astrometry \citep{GaiaCollaboration2016,GaiaCollaboration2026DR4}.
Astronomers can now refit published astrometric orbits from the non-single-star (NSS) catalog and examine the residuals of individual transits \citep{Arenou2026}.
In searches for planets, brown dwarfs, and compact companions, small systematic shifts in position can bias the inferred orbital parameters \citep{ElBadry2023,ElBadry2024,Sozzetti2026}.

One source of such shifts is chromaticity.
Across \gaia's broad $G$ passband, the shape of a stellar image varies with wavelength, so its measured centroid depends on the star's spectral energy distribution (SED) \citep{Rowell2021,Lindegren2021a}.
The Astrometric Global Iterative Solution (AGIS) uses each star's effective wavenumber $\nueff$ to model this dependence.
In DR4, AGIS holds the large-scale along-scan (AL) color coefficients fixed over intervals that typically span two months \citep[][Section~3.4 and Appendix~B]{Hernandez2026}.
Faster changes in the chromatic response can therefore leave residual shifts in the published positions.

We trace residual chromaticity by comparing the mean AL residuals of single stars in \gaia's two fields of view (FoVs).
For stars of intermediate color, the difference stays close to zero.
For M~dwarfs and extreme-blue stars, it changes sign over time.
The mean offsets of these two populations are strongly anticorrelated across calibration intervals (Figure~\ref{fig:timeseries}(a)).
These averages can conceal substantial changes within an interval.
In one interval, the means had opposite signs, yet both offsets fell by about $200\,\uas$ (Figure~\ref{fig:intragranule}).

Residual chromaticity matters for companion searches at both color extremes.
Giant planets and brown dwarfs orbiting nearby M~dwarfs can induce photocenter motions comparable in amplitude to the chromatic shifts \citep{Kervella2026,Sozzetti2026}.
For hot subdwarfs and hot white dwarfs, the photocenter semimajor axis $a_0$ helps constrain the nature of unseen companions.
For example, \citet{Nelemans2026} used \gaia\ DR4 astrometry to identify white dwarfs with possible neutron star or black hole companions.

Depending on the scan angles and orbital phases sampled by \gaia, a fit can absorb part of the chromatic signal, biasing the inferred orbit's size or shape.
Even shifts that are small compared with the orbit can increase the residual scatter, raising both the goodness-of-fit statistic ($\gof$) and the fitted astrometric jitter.
Greater jitter can inflate the formal uncertainties in the orbital parameters.
Selecting candidates by fit quality \citep[e.g.,][]{Andrews2022,Shahaf2023} may also introduce a color bias.

One approach to residual chromaticity is to fit a constant adjustment to each star's effective wavenumber \citep{Kervella2026}.
The resulting positional correction varies with the color sensitivity reported for each transit.
A single coefficient can rescale this pattern but cannot change its dependence on time or focal-plane position.

We investigate how well single-star observations predict chromatic shifts in binary astrometry.
We calibrate separate empirical templates for M~dwarfs and extreme-blue stars, fitting the coefficients jointly with each calibration star's five astrometric parameters.
Each template describes how the shifts vary with time, color, and focal-plane position.
Applying the fixed template to individual transits before fitting the orbit adds no free parameters to the orbital model.

We characterize residual chromaticity in DR4 (Section~\ref{sec:data_residuals}), then calibrate the templates and test them on single stars in sky regions excluded from calibration (Section~\ref{sec:templates}).
In Section~\ref{sec:validation}, we test how well fitted orbits predict withheld observations of real binaries and use blind period searches to assess the recovery of injected orbits.
Section~\ref{sec:software_products} presents our open-source Python package and two catalogs of refitted binary orbits.
We discuss the astrophysical implications and limitations in Section~\ref{sec:discussion_limits} and summarize our findings in Section~\ref{sec:conclusions}.

%% file: sections/02_data_residuals.tex
\section{Data and Empirical Chromatic Residuals}
\label{sec:data_residuals}

\subsection{\gaia\ DR4 Epoch Astrometry and Transit Geometry}
\label{sec:data_sources}

Our basic observable is the mean AL position of a star during a single transit across \gaia's focal plane.
We obtain individual CCD measurements from the DR4 \texttt{Epoch\allowbreak Astrometry\allowbreak Golden\allowbreak Sample} and from the per-source \texttt{EPOCH\_\allowbreak ASTROMETRY} files distributed through the \gaia\ Archive's DataLink service.
The published positions (\texttt{centroid\_\allowbreak pos\_al}) already include the AGIS color calibration \citep[][Section~5.1 and Appendix~D.1]{Hernandez2026}.
Throughout this paper, Raw denotes a fit to the transit positions without any further chromaticity correction.

For single stars, we exclude transits flagged for blending or multiple peaks.
Each remaining transit must have at least five valid CCD measurements used by AGIS, all with finite, positive uncertainties.
For binary refits, we use the \texttt{EPOCH\_\allowbreak FLAGS\_NSS} masks to select the transits and CCD measurements used in the published solution.
Within each transit, we average the AL positions and reception times using the same inverse-variance weights.
For binaries, we multiply the transit uncertainties by the transit unit-weight error ($\tuwe$) when indicated by the catalog \citep[][Section~2.3]{Arenou2026}.

\gaia's observing mode depends on source brightness.
Bright sources are observed in two-dimensional windows (window class~0, WC0) and fainter sources in one-dimensional windows (WC1 and WC2), with nominal transitions at $G=13$ and 16.
At $G\lesssim12$, exposure gates also affect the point and line spread functions (\mbox{PSF/LSF}).
The chromatic response may therefore differ across observing modes.

We use the spacecraft reception time $t$ to identify the calibration interval (granule) of each transit and its phase $\tau$ within that interval.
Following \citet[][Equations~(1)--(2)]{Hernandez2026}, we express $t$ in revolutions on \gaia's on-board mission timeline (\obmt),
\begin{equation}
  \obmt \simeq 1717.6256 + 4\,d_{\mathrm{rec}},
  \label{eq:obmt}
\end{equation}
where $d_{\mathrm{rec}}$ is the number of days from J2015.0 to $t$ on the Barycentric Coordinate Time (TCB) scale.
Table~\ref{tab:app_granules} lists the boundaries of the 32 AGIS color calibration granules (G01--G32) \citep[][Figure~B.3]{Hernandez2026}.

We model stellar motion at the barycentric arrival time $t_{\mathrm{B}}=t+\Delta t$.
We evaluate proper motion relative to the DR4 reference epoch J2017.5 and orbital phase at $t_{\mathrm{B}}$.
\gaia\ provides both the barycentric time correction $\Delta t$ and the AL parallax factors \citep[][Equations~(6)--(8) and Appendix~D.1]{Hernandez2026}.

To identify the FoV and locate each transit on the focal plane, we decode the low-order bits of the 64-bit integer \texttt{transit\_id}.
These bits give the FoV index, the CCD row in the astrometric field (AF), and the AF1 reference acquisition pixel,
\begin{equation}
  \begin{aligned}
    f_{\mathrm{idx}} &= (\texttt{transit\_id} \gg 15)\,\&\,3, \\
    r_{\mathrm{CCD}} &= (\texttt{transit\_id} \gg 12)\,\&\,7, \\
    p_{\mathrm{AF1}} &= \texttt{transit\_id}\,\&\,4095,
  \end{aligned}
  \label{eq:tid_decode}
\end{equation}
where $f_{\mathrm{idx}}=0$ and 1 correspond to $\fovone$ and $\fovtwo$, respectively, and $r_{\mathrm{CCD}}$ ranges from 1 to 7.

For template calibration (Section~\ref{sec:templates}), we fit only ungated WC1 transits in G02--G32, requiring at least 35 per star.

To measure the inter-FoV offset, we fit a five-parameter astrometric model to each single star's full time series.
The fit includes all valid transits from both FoVs and all observing modes (at least 35 in total).
As in the DR4 astrometric orbit model, we omit the additional color parameter (\texttt{pseudocolour}) \citep[][Section~2.5.2]{Arenou2026}.
We then select the residuals from ungated WC1 transits to trace the offset across calibration intervals (Figure~\ref{fig:timeseries}(a)) and within them (Figure~\ref{fig:intragranule}).
To examine the magnitude dependence, we compare the inter-FoV offset across magnitude bins in a common time window, retaining all observing modes (Figure~\ref{fig:timeseries}(b)).

\subsection{Time and Magnitude Dependence of the Inter-FoV Offset}
\label{sec:single_star_props}

We selected $11{,}555$ single stars with median epoch $G$ magnitudes between 7 and 15.8.
M~dwarfs and extreme-blue stars span opposite ends of the color range, with mid-color control stars as a reference.
Field red giants and M~dwarfs have similar median effective wavenumbers but different spectral energy distributions, allowing us to test how well $\nueff$ alone describes the chromatic response.

For all four populations, we required a renormalized unit-weight error $\ruwe < 1.4$, $\ipdmp = 0$, \texttt{non\_single\_star} $= 0$, and no blending flags.
We excluded targets reserved for binary validation and stars with a membership probability of at least 0.5 in either Magellanic Cloud.
Within each population and magnitude bin, we capped the number of stars per HEALPix level-2 (L2) sky cell to limit the influence of densely sampled regions.

For M~dwarfs, we required $1.30 \le \nueff < 1.32\,\ums$, $\bprp > 2$, and $G \ge 9.5$.
To select nearby dwarfs, we also required $\varpi > 1\,\mas$, $\varpi/\sigma_\varpi > 10$, and $\mg > 7.5$.
We selected extreme-blue stars with $1.79 \le \nueff < 1.82\,\ums$ and $\bprp < -0.10$.
For mid-color control stars, we required $1.50 \le \nueff \le 1.56\,\ums$ and $\log g \ge 4$.
We selected field red giants with $\nueff < 1.355\,\ums$, $\log g < 3.5$, and either $\varpi < 0.8\,\mas$ or $\mg < 3.5$.

For each population, we define the inter-FoV offset in a given time or magnitude bin as
\[
  \Delta a = \langle \epsilon \rangle_{\fovtwo} - \langle \epsilon \rangle_{\fovone},
  \qquad \epsilon = \mathrm{AL}_{\mathrm{obs}} - \mathrm{AL}_{5\mathrm{p}} .
\]
A positive $\Delta a$ indicates a larger mean AL residual in $\fovtwo$.
In each bin, we clip once per FoV before computing the inverse-variance-weighted means.
We retain transits with $|\epsilon - \mathrm{median}(\epsilon)| \le 3.5 \max(30\,\uas,\,1.4826\,\mathrm{MAD})$, where MAD is the median absolute deviation.
We estimate pointwise $95\%$ confidence intervals from $2{,}000$ bootstrap resamples of L2 sky cells, using the same draws for both FoVs.

\begin{figure*}[tbp]
  \centering
  \includegraphics[width=\textwidth]{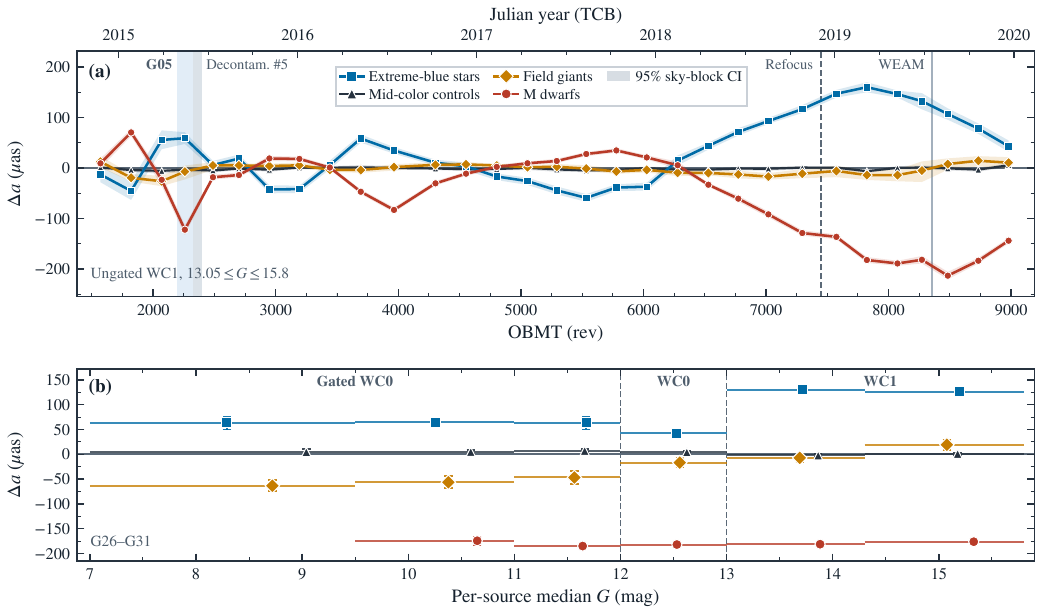}
  \caption{Inter-FoV offset $\Delta a = \langle \epsilon \rangle_{\fovtwo} - \langle \epsilon \rangle_{\fovone}$ from Raw five-parameter fits for four single-star populations in \gaia\ DR4.
  (a)~Granule means for $5{,}691$ stars ($13.05 \le G \le 15.8$) from ungated WC1 transits in G02--G32. Points mark granule midpoints in \obmt\ at reception. Vertical guides mark mission events \citep[][Table~2]{Hernandez2026}, including the Whitehead Eclipse Avoidance Maneuver (WEAM).
  (b)~Magnitude dependence for $11{,}555$ stars ($7 \le G \le 15.8$), including all window classes and gate settings. For this panel alone, we use $t_{\mathrm{B}}$ in Equation~(\ref{eq:obmt}) to select $[7449,8859)\,\mathrm{rev}$ (approximately G26--G31). Dashed lines mark the nominal gate ($G=12$) and WC0/WC1 ($G=13$) boundaries. Points mark median $G$ values and horizontal bars span the bins. Shading in (a) and vertical bars in (b) show pointwise $95\%$ L2 sky-block bootstrap intervals.}
  \label{fig:timeseries}
\end{figure*}

The inter-FoV offsets of M~dwarfs and extreme-blue stars change sign over time and are strongly anticorrelated across the 31 granules (Pearson $r=-0.902$, Figure~\ref{fig:timeseries}(a)).
The rms of the granule means is about $96\,\uas$ for M~dwarfs and $72\,\uas$ for extreme-blue stars, compared with $3\,\uas$ for mid-color control stars and $10\,\uas$ for red giants.

In a fixed time window late in the DR4 observing period (Figure~\ref{fig:timeseries}(b)), the M-dwarf offset stays near $-180\,\uas$ over $9.5 \le G \le 15.8$.
The extreme-blue offset changes most sharply near the nominal WC0/WC1 boundary at $G=13$, rising from $+42$ to $+130\,\uas$ in the adjacent bins.
The mid-color control-star offset stays close to zero throughout.

At comparable magnitudes, field red giants show much smaller offsets than M~dwarfs despite their similar median $\nueff$.
This contrast suggests that spectral features such as the strong molecular absorption bands in M~dwarfs may also influence the chromatic response \citep{Kirkpatrick1991,Rowell2021,Hernandez2026}.

\begin{figure*}[tbp]
  \centering
  \includegraphics[width=\textwidth]{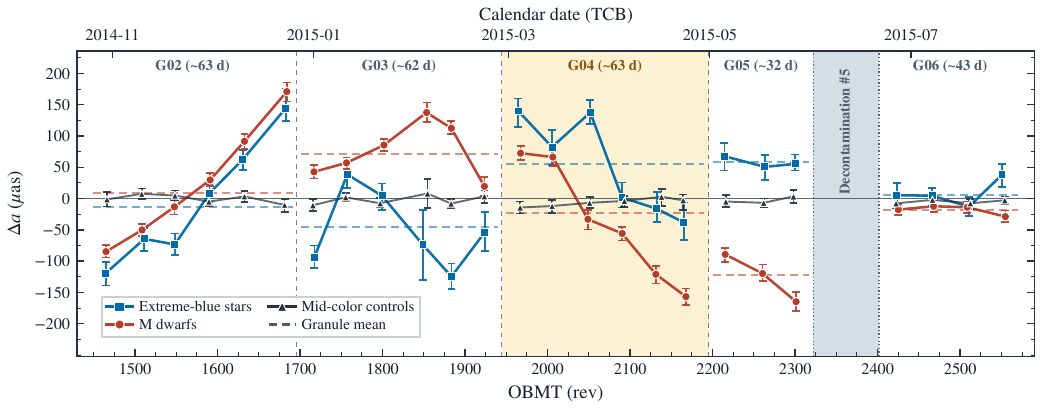}
  \caption{Inter-FoV offset $\Delta a$ in approximately 10-day bins across G02--G06, measured from ungated WC1 transits of M~dwarfs, extreme-blue stars, and mid-color controls in Figure~\ref{fig:timeseries}(a). Vertical bars show pointwise $95\%$ L2 sky-block bootstrap intervals. Horizontal dashed lines give the full-granule means for M~dwarfs and extreme-blue stars. Amber shading highlights G04 and gray-blue shading marks the gap during the fifth decontamination.}
  \label{fig:intragranule}
\end{figure*}

The granule means in Figure~\ref{fig:timeseries}(a) conceal substantial variations on shorter timescales.
Figure~\ref{fig:intragranule} divides the first five granules into bins of about 10 days.
In G04 (shaded), the horizontal dashed lines show mean offsets of opposite sign for M~dwarfs ($-23.4\,\uas$) and extreme-blue stars ($+55.6\,\uas$).
Yet both populations have positive offsets in the first bin and negative offsets in the last.

From the first bin to the last, the offsets change by $-229.3\,\uas$ for M~dwarfs ($95\%$ confidence interval $[-247.4,-211.6]\,\uas$) and $-178.3\,\uas$ for extreme-blue stars ($[-213.8,-135.4]\,\uas$).

The mid-color control-star offset remains close to zero.
In G02, the M-dwarf and extreme-blue offsets both rise.
A single offset per granule can thus conceal a \mbox{sign reversal}.

To test whether sampling changes could explain the G04 drift, we fitted linear trends to the unbinned residuals in each FoV.
Adjusting for magnitude, effective wavenumber, focal-plane position, across-scan drift rate, and sky position changed the estimated drift by less than $10\%$ in either population.
We therefore allow the offset to vary linearly within each granule (Section~\ref{sec:tpl_form}).

We reprocessed the $2{,}187$-star extreme-color subset from Figure~\ref{fig:timeseries}(a) with ESA's \texttt{gaiasupdate} (v1.1.2, \mbox{\citealt{Gaiasupdate2026}}).
The resulting granule-mean inter-FoV offsets agreed with the Raw curves to within $0.09\,\uas$ rms (Pearson $r > 0.99999$ for both populations).
Because it uses the same transit-level observations, this replay is an implementation cross-check rather than an independent AGIS calibration test.

To reduce sensitivity to slow photocenter motion, we paired consecutive transits of the same star in opposite FoVs separated by $106.5 \pm 2\,\mathrm{min}$.
For the $5{,}691$ single stars in Figure~\ref{fig:timeseries}(a), we took the median paired difference per star in each granule, then the median across stars. Across 31 granules, the M-dwarf and extreme-blue curves remained strongly anticorrelated (Pearson $r = -0.885$), while the granule medians for the mid-color controls had an rms of $4.13\,\uas$.

Of the stars in Figure~\ref{fig:intragranule}, 62 M~dwarfs and 26 extreme-blue stars had such pairs in both the first and last thirds of G04.
For M~dwarfs, the median within-star change in the paired difference was $-178.8\,\uas$.
For extreme-blue stars, the $95\%$ confidence interval for the median change included zero.

We next test whether the quality of published DR4 orbital fits also varies with stellar color.

\subsection{Color Dependence of Orbital Fit Quality and Sample Selection}
\label{sec:cat_census}

\begin{table}[tbp]
  \caption{Orbital Fit Quality across Stellar Populations in \gaia\ DR4}
  \label{tab:cat_gof}
  \centering
  \scriptsize
  \setlength{\tabcolsep}{1.6pt}
  \begin{tabular*}{\columnwidth}{@{\extracolsep{\fill}}lrrr@{}}
    \toprule
    Class ($\bprp$, $\mg$ cut) & $N$ & $\gof\ge4$ & $\gof\ge5$ \\
    \midrule
    \multicolumn{4}{@{}l}{\emph{WC0 ($G \in [9, 13)$)}} \\
    M~dwarf ($\ge 2.2$, $> 7$) & $123$ & $99.2\%$ & $97.6\%$ \\
    Red giant ($\ge 2.0$, $< 3$) & $27$ & $59.3\%$ & $55.6\%$ \\
    AFGK ($[0.6, 1.2)$) & $33{,}872$ & $12.9\%$ & $8.8\%$ \\
    \midrule
    \multicolumn{4}{@{}l}{\emph{WC1 ($G \in [13, 16)$)}} \\
    M~dwarf ($\ge 3.0$, $> 7$) & $217$ & $58.5\%$ & $41.0\%$ \\
    sdB ($< -0.1$, $[2, 8.5]$) & $34$ & $55.9\%$ & $41.2\%$ \\
    M~dwarf ($\ge 2.2$, $> 7$) & $4{,}307$ & $38.8\%$ & $26.5\%$ \\
    AFGK ($[0.6, 1.2)$) & $100{,}141$ & $2.4\%$ & $1.6\%$ \\
    \midrule
    \multicolumn{4}{@{}l}{\emph{WC2 ($G \in [16, 20)$)}} \\
    M~dwarf ($\ge 2.2$, $> 7$) & $6{,}956$ & $1.5\%$ & $0.8\%$ \\
    AFGK ($[0.6, 1.2)$) & $4{,}150$ & $0.4\%$ & $0.2\%$ \\
    \bottomrule
  \end{tabular*}
  \tabnotes{\columnwidth}{\textbf{Note.} The survey covers 60 high-latitude HEALPix L2 cells and includes published \texttt{Orbital} solutions with $a_0/\sigma_{a_0} > 10$ and $\ipdmp = 0$.
  WC0, WC1, and WC2 refer to nominal ranges in catalog $G$ magnitude. WC2 lies outside our calibration range.
  Parentheses give the cuts on $\bprp$ and $\mg$ in magnitudes. We used only color to identify AFGK stars. The redder WC1 M~dwarfs are a subset of the broader M-dwarf sample in that bin. The sdB row lists photometrically selected hot subdwarf candidates.}
\end{table}

In a high-latitude survey covering $31\%$ of the sky, we find that high orbital $\gof$ values are much more common at both color extremes (Table~\ref{tab:cat_gof}).\footnote{We classified the systems using broadband photometry because many binaries lack a value of $\nueff$ in \texttt{GaiaSource}. Requiring a reported value would preferentially select systems with high $\gof$.}
In the WC1 magnitude range ($13 \le G < 16$), the fraction of systems with $\gof \ge 4$ is $2.4\%$ for AFGK binaries and $38.8\%$ for M-dwarf binaries.
At the blue end, 19 of the 34 photometrically selected hot subdwarf candidates ($55.9\%$) also have $\gof \ge 4$.
The gap between the M-dwarf and AFGK fractions is widest in the brightest bin and narrows considerably at $16 \le G < 20$.

To test whether the M-dwarf--AFGK contrast in $\gof$ persists at comparable brightness and orbital significance, we selected binaries with both astrometric (\texttt{Orbital}) and single-lined spectroscopic (\texttt{SB1}) solutions.
We required the astrometric period to differ from the spectroscopic period by less than $15\%$.
For each M-dwarf binary, we selected a group of AFGK binaries matched in $G$ magnitude and orbital significance.\footnote{We required $10 \le G < 15.8$, $|b| \ge 20^\circ$, and $\ipdmp = 0$, with no additional cut on orbital significance. M~dwarfs satisfy $\bprp \ge 2.1$ and $\mg > 7$. Each group includes all AFGK binaries with $|\Delta G| < 0.25$ and $|\Delta\log_{10}(a_0/\sigma_{a_0})| < 0.15$ relative to the M~dwarf.}
All 78 M-dwarf binaries had a higher published astrometric $\gof$ than the median of their respective comparison groups.
These results are consistent with a contribution from residual chromaticity and illustrate how a fixed upper limit on $\gof$ can alter the color distribution of a binary sample.

Color-dependent selection also matters when choosing single stars for calibration.
In a reference sample spanning $13 \le G \le 16$, requiring zero astrometric excess noise retained $84\%$ of the mid-color controls, $65\%$ of the M~dwarfs, and $54\%$ of the extreme-blue stars (Table~\ref{tab:app_excess_noise}).
The losses at both color extremes were particularly pronounced at the bright end of this range.
We therefore do not require zero astrometric excess noise when selecting calibration stars (Section~\ref{sec:training_pools}).

%% file: sections/03_templates.tex
\section{Empirical Chromaticity Templates}
\label{sec:templates}

Figures~\ref{fig:timeseries} and~\ref{fig:intragranule} show how the difference in mean along-scan residuals between \gaia's two fields of view varies with time and magnitude.
To correct individual transits, we estimate the chromatic offset separately for each field of view.
We construct one empirical template for M~dwarfs and another for extreme-blue stars.
Both describe how the offset varies with time, effective wavenumber, and position on the focal plane. The templates are intended for all-sky application, although their calibration and validation samples use the selection and sky partition described below.

\subsection{Single-Star Selection and Spatial Holdouts}
\label{sec:training_pools}

\begin{figure*}[tbp]
  \centering
  \includegraphics[width=\textwidth]{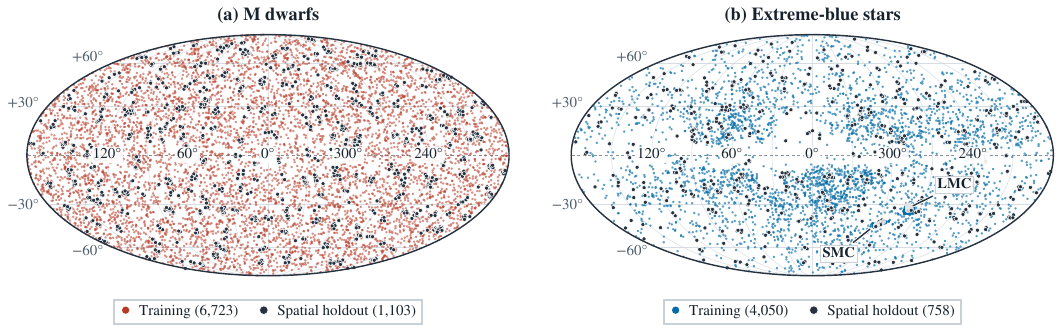}
  \caption{Sky distribution of the single-star calibration and validation samples in Galactic coordinates (Mollweide projection).
  Red and blue points mark the stars used to calibrate the templates for (a)~M~dwarfs and (b)~extreme-blue stars, respectively.
  Dark circles mark stars in sky regions reserved for validation.
  The dashed line marks the Galactic plane.
  Panel~(b) labels the Large and Small Magellanic Clouds (LMC and SMC).}
  \label{fig:sky}
\end{figure*}

We selected candidate single stars from \gaia\ DR4 \citep{GaiaCollaboration2026DR4,Hernandez2026} by color and catalog $G$ magnitude (Table~\ref{tab:domain_config}).
To measure how the correction varies with color, we sampled a wider range of effective wavenumber in each population than in Section~\ref{sec:single_star_props}.
We used parallax and absolute magnitude to select nearby M~dwarfs.
An additional requirement of $\bprp > 2$ would exclude some of these stars near $\nueff = 1.35\,\ums$.
For extreme-blue stars, we required $\bprp < -0.10$ so that the broadband color was consistent with the high effective wavenumber.

We excluded known binaries, resolved close pairs, duplicate sources, high-risk variables, and likely extragalactic contaminants \citep{GaiaCollaboration2026DR4,Fabricius2026}.
We also excluded targets reserved for binary validation and external comparisons.
We required a catalog $\ruwe$ below 1.4 for both the calibration and validation samples.
To screen for excess scatter among CCD measurements within a transit, we recomputed $\tuwe$ for each star using only the selected ungated WC1 transits.

To test how well the correction transfers to other parts of the sky, we reserved one or two HEALPix level-4 (L4) cells within each L2 cell for validation.
We used the same sky partition for both populations, so no star in a reserved cell contributed to either template.
The resulting sample comprises $10{,}773$ stars for calibration and $1{,}861$ for spatial validation (Figure~\ref{fig:sky}).

Figure~\ref{fig:sky}(b) shows the concentration of extreme-blue stars toward the Magellanic Clouds (MCs).
Of the $758$ extreme-blue stars reserved for validation, $207$ are likely members of the Clouds and lie in just two L4 cells.
We report their results separately so that these two fields do not dominate the statistics for extreme-blue stars.
The remaining $551$ extreme-blue stars and all $1{,}103$ M~dwarfs in the reserved fields form our primary validation sample of $1{,}654$ stars.

\subsection{Template Model and Calibration}
\label{sec:tpl_form}

The inter-FoV offset varies both across granules (Figure~\ref{fig:timeseries}(a)) and within them (Figure~\ref{fig:intragranule}).
We therefore fit an intercept and a linear time trend for each granule $j$ and field of view $f$.
Adding terms for color and focal-plane position gives the predicted chromatic AL offset in $\mas$,
\begin{equation}
  \begin{aligned}
    C_{j,f} ={}& c_{0,jf} + c_{\tau,jf}\,\tilde{\tau} + c_{\nu,jf}\,\Delta\nueff \\
               & + c_{x,jf} x + c_{z,jf} z .
  \end{aligned}
  \label{eq:template}
\end{equation}
Here $\Delta\nueff=\nueff-\nuref$ is the difference between the transit's effective wavenumber and the reference value for its population (Table~\ref{tab:domain_config}).
We fit M~dwarfs and extreme-blue stars independently, allowing the corrections to differ in amplitude and sign.
The 31 granules G02--G32 and two fields of view define 62 calibration cells, giving 310 coefficients per template.

Let $u = \obmt(t)$ denote the spacecraft reception time in \obmt\ revolutions (Equation~(\ref{eq:obmt})), and let $u_j^-$ and $u_j^+$ denote the granule boundaries (Table~\ref{tab:app_granules}).
The normalized phase and focal-plane coordinates are
\begin{equation}
  \begin{aligned}
    \tau &= 2\frac{u-u_j^-}{u_j^+-u_j^-}-1 \in [-1,1), \\
    x &= \frac{r_{\mathrm{CCD}}-4}{3}, \qquad
    z = \frac{p_{\mathrm{AF1}}-997}{983}.
  \end{aligned}
  \label{eq:fp_coords}
\end{equation}
For M~dwarfs, $\tilde{\tau}=\tau$.
To limit extrapolation for extreme-blue stars, we obtain $\tilde{\tau}$ by clipping $\tau$ at the 1st and 99th percentiles of the training phases in each cell.

We derive both focal-plane coordinates from \texttt{transit\_id} (Equation~(\ref{eq:tid_decode})).
The CCD row determines $x$, and the AF1 reference pixel gives an approximate position $z$ within the row.
Table~\ref{tab:app_ablation} quantifies the contribution of each focal-plane term.

We subtract the calibrated offset directly from each transit position,
\begin{equation}
  \mathrm{AL}_{\mathrm{corr}} = \mathrm{AL}_{\mathrm{raw}} - C_{j,f}.
  \label{eq:al_corr}
\end{equation}
We apply no correction during G01 or in the gaps between granules.
Fitting the corrected positions (Template) adds no free parameters to the astrometric or orbital model.
For comparison, Raw uses the original positions, and Static scales the transit-dependent \texttt{colour\_\allowbreak factor\_al} by one fitted coefficient per star.

A five-parameter fit can absorb chromatic shifts that correlate with time or with the parallax factors.
Using the residuals alone could thus underestimate the correction.
We account for this covariance by fitting the template coefficients jointly with each calibration star's five astrometric parameters.

To limit the influence of densely sampled regions such as the Magellanic Clouds, we balance inverse-variance weights across HEALPix L2 sky cells, median epoch $G$ magnitude, and $\nueff$. Details are given in the reproducibility archive.

To avoid mistaking chromatic shifts for outliers, we fit a temporary five-parameter solution together with the first three terms of Equation~(\ref{eq:template}) ($1$, $\tilde{\tau}$, $\Delta\nueff$) solely for one-pass outlier rejection in each cell.
We subtract this trend, divide by the formal AL uncertainties, and reject values more than $3.5\times1.4826\,\mathrm{MAD}$ from the cell median.
After this single pass, we rescale the weights in each cell to preserve the sum of the retained transits' inverse variances.

With the final weights $w_{si}$ fixed, we minimize the penalized sum of squares
\begin{equation}
  \begin{aligned}
    \mathcal{L} ={}& \sum_{s,i} w_{si}
      \bigl[y_{si}-\boldsymbol{a}_{si}^{\mathrm{T}}\boldsymbol{\theta}_s
      -C_{si}(\boldsymbol{c})\bigr]^2 \\
      &+ \boldsymbol{c}^{\mathrm{T}}\boldsymbol{\Lambda}\boldsymbol{c}.
  \end{aligned}
  \label{eq:joint_fit}
\end{equation}
For transit $i$ of star $s$, we model the observed AL position $y_{si}$ as the sum of the five-parameter prediction $\boldsymbol{a}_{si}^{\mathrm{T}}\boldsymbol{\theta}_s$ and the offset $C_{si}(\boldsymbol{c})$ from Equation~(\ref{eq:template}).
The diagonal ridge penalty $\boldsymbol{\Lambda}$ applies only to the template coefficients $\boldsymbol{c}$ (Table~\ref{tab:domain_config}).

Using a QR decomposition, we project out each star's five astrometric terms from both the weighted observations and the weighted template design matrix.
The resulting Schur complement yields a $310\times310$ linear system for each template.
In Section~\ref{sec:tpl_calibration} we examine how the correction affects parallaxes.

\subsection{Calibration Coverage and Parallax Shifts}
\label{sec:tpl_calibration}

\begin{table*}[tbp]
  \caption{Single-Star Calibration Samples and Model Configuration}
  \label{tab:domain_config}
  \centering
  \footnotesize
  \renewcommand{\arraystretch}{1.10}
  \setlength{\tabcolsep}{4pt}
  \begin{tabular*}{\textwidth}{@{\extracolsep{\fill}}l >{\raggedright\arraybackslash}p{5.2cm} >{\raggedright\arraybackslash}p{5.2cm}@{}}
    \toprule
    Parameter / Metric & Red M-Dwarf Template & Extreme-Blue Template \\
    \midrule
    Effective wavenumber domain ($\nuref$) & $[1.22, 1.35)\,\ums$ ($1.31\,\ums$) & $[1.77, 1.90)\,\ums$ ($1.80\,\ums$) \\
    Primary WC1 $G$ range & $13.05 \le G \le 15.8$ & $13.0 \le G \le 15.8$ \\
    Single-star selection cuts & $\varpi > 1\,\mas$, $\mg > 7.5$, $\varpi/\sigma_\varpi > 10$, $0 < \ruwe < 1.4$, $\tuwe \le 1.15$ & $\bprp < -0.10$, WC1 $\ge 80\%$, $0 < \ruwe < 1.4$, $\tuwe \le 1.25$ \\
    Within-granule phase bounds & $[-1, 1)$ & Per-cell $1\%$--$99\%$ quantiles \\
    Ridge penalties $(\lambda_0,\lambda_\tau,\lambda_\nu,\lambda_x,\lambda_z)$ & $(1,100,50,100,100)$ & $(1,80,100,80,80)$ \\
    Training stars (HEALPix L2 / L4) & $6{,}723$ ($192$ / $2{,}402$) & $4{,}050$ ($190$ / $1{,}627$; $685$ MC, $0.86\%$ wt.) \\
    Spatial holdout stars (L2 / L4) & $1{,}103$ ($192$ / $302$) & $758$ ($551$ non-MC + $207$ MC; $187$ / $290$) \\
    Retained training transits (clipped) & $538{,}374$ ($0.26\%$ clipped) & $316{,}320$ ($0.30\%$ clipped) \\
    Scaled condition number (full rank $310$) & $15.77$ & $17.67$ \\
    \bottomrule
  \end{tabular*}
  \tabnotes{\textwidth}{\textbf{Note.} Before outlier clipping, the calibration and holdout samples together contain $12{,}634$ stars and $1{,}004{,}783$ ungated WC1 transits in G02--G32.
    Each transit includes measurements from at least five AF CCDs. We required at least 35 such transits per star, at least 50 internal CCD degrees of freedom, and a full-rank five-parameter design matrix.
    For each extreme-blue star, ungated WC1 transits account for at least $80\%$ of all valid transits in G02--G32.
    After eliminating the stellar parameters, we scale each unregularized normal matrix to unit diagonal to compute its rank and condition number.
    The listed ridge penalties apply in each calibration cell. The units are $\mas^{-2}\,\mu\mathrm{m}^{-2}$ for $\lambda_\nu$ and $\mas^{-2}$ for the other four penalties.}
\end{table*}

Table~\ref{tab:domain_config} gives the color and magnitude ranges covered by the two calibration samples.
In both samples, each of the 62 calibration cells contains at least $1{,}870$ transits spanning all seven CCD rows.
Both reduced normal matrices are full rank before regularization.
Candidate members of the Magellanic Clouds make up about one in six extreme-blue calibration stars (Figure~\ref{fig:sky}(b)) and contribute less than $1\%$ of the total weight of the extreme-blue sample after balancing.

A shift common to both fields of view at a given time cancels in their difference and can therefore go undetected in Figures~\ref{fig:timeseries} and~\ref{fig:intragranule}.
An annual component of this shift could still affect the fitted parallaxes.
To check for such a signal, we averaged the fitted intercepts $c_{0,jf}$ (Equation~(\ref{eq:template})) over the two fields of view in each granule $j$.
We fitted a constant and a $365.25$-day sinusoid to the 31 averages at the granule midpoints, giving equal weight to each granule.
The fitted semi-amplitudes were $2.85\,\uas$ for M~dwarfs and $3.55\,\uas$ for extreme-blue stars, as a descriptive diagnostic.

We then measured the change in individual parallaxes using five-fold spatial cross-validation within each calibration sample.
All stars in a given HEALPix L4 cell belonged to the same fold.
In each round, we calibrated the template on four folds.
For each star in the remaining fold, we refitted the five astrometric parameters with and without the correction.

The median change in parallax ($\Delta\varpi=\varpi_{\mathrm{Template}}-\varpi_{\mathrm{Raw}}$) was $-0.32\,\uas$ for M~dwarfs and $+0.34\,\uas$ for extreme-blue stars.
In both populations, the median of $|\Delta\varpi|$ was about $5\,\uas$.
Assessing the absolute parallax zero point requires independent distance standards \citep{Lindegren2021b,Groenewegen2021,MaizApellaniz2022,Hernandez2026}.

\subsection{Single-Star Validation in Independent Sky Regions}
\label{sec:single_star_validation}

\begin{figure*}[!t]
  \centering
  \includegraphics[width=\textwidth]{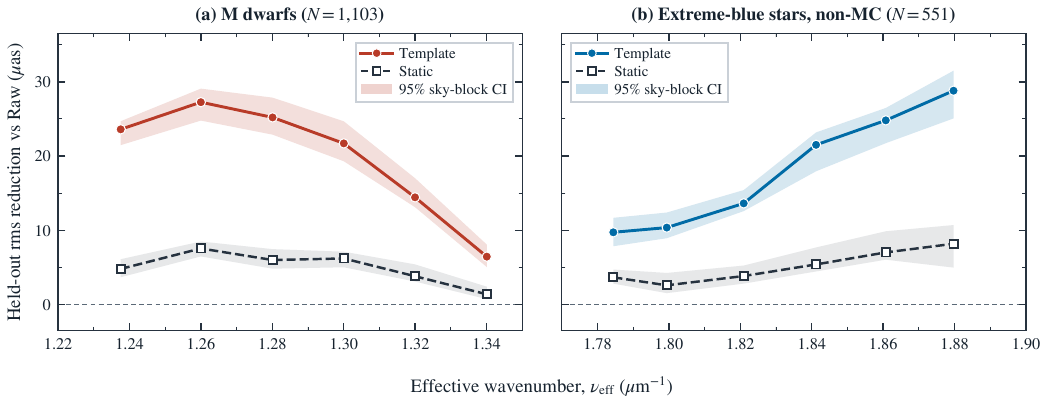}
  \caption{Reduction in the rms prediction error of along-scan positions as a function of effective wavenumber for (a)~$1{,}103$ M~dwarfs and (b)~$551$ extreme-blue stars without a Magellanic Cloud membership flag.
  Filled circles (solid lines) and open squares (dashed lines) show the reductions relative to Raw for Template and Static, respectively.
  Positive values indicate smaller prediction errors.
  Each point shows the median per-star reduction at the median catalog $\nueff$ in that bin.
  Shaded bands show pointwise $95\%$ confidence intervals from bootstrap resampling of HEALPix L2 sky cells.}
  \label{fig:holdout_color}
\end{figure*}

We next tested whether the correction improved predictions of along-scan positions for stars in sky regions excluded from calibration (Figure~\ref{fig:sky}).
Throughout this test, we kept the template coefficients fixed and used only ungated WC1 transits.
We divided each granule from G02 to G32 into five equal intervals of phase $\tau$.
In each of the five rounds, we withheld the same phase interval across all granules.
For each star, we fitted the stellar parameters to the remaining transits using inverse-variance weights and predicted the withheld positions.

Raw, Static, and Template each yielded one prediction per transit.
For each star and model, we combined the residuals from all five folds to compute a single unweighted rms.
We calculated the reduction relative to Raw for each star before taking the median.
The $95\%$ confidence intervals for the medians come from $10{,}000$ bootstrap resamples of HEALPix L2 sky cells.

In the primary sample of $1{,}654$ stars, Template reduced the rms relative to Raw for $94.9\%$ of the M~dwarfs and $96.0\%$ of the extreme-blue stars.
The median reduction was $20.1\,\uas$ ($18.8$--$21.2\,\uas$) for M~dwarfs and $16.7\,\uas$ ($15.2$--$18.2\,\uas$) for extreme-blue stars.
These gains were more than three times those obtained with Static ($4.8$ and $4.9\,\uas$, respectively).
In each population, about $93\%$ of the stars had a lower rms with Template than with Static.

Figure~\ref{fig:holdout_color} shows that Template yielded a larger median reduction than Static in all 12 wavenumber bins.
For M~dwarfs, the gain with Template peaked at $27.3\,\uas$ for $1.25 \le \nueff < 1.27\,\ums$ and declined toward the bluer edge of the sample.
For extreme-blue stars, the gain increased steadily from $9.7$ to $28.8\,\uas$ toward the bluest bin.
Template also improved predictions for $195$ of the $207$ likely Magellanic Cloud members analyzed separately, with a smaller median gain of $8.4\,\uas$ relative to Raw.

For a separate fold-assignment check, we used $31$ extreme-blue stars to compare two ways of assigning transits to the five folds.
We grouped transits by granule phase in one test and by time in the other, starting a new group after each gap of more than four days.
Template reduced the rms relative to Raw for the same $30$ stars in both tests.

We also tested the correction at brighter magnitudes and in other observing modes.
Template reduced the rms relative to Raw for $70$ of $80$ brighter M~dwarfs ($9.5 \le G < 13.05$), with a median gain of $10.8\,\uas$.
These stars sample only the two ends of the M-dwarf color range, and most share L4 cells with the calibration stars.

Of the $758$ extreme-blue stars reserved for validation, $225$ had observations in multiple modes.
Template yielded a lower total $\chi^2$ than both Raw and Static only for ungated WC1 transits.
For the few WC0 and gated transits, the total $\chi^2$ was higher with Template than with Raw.
For WC2 transits, it was lower than with Raw but higher than with Static.
These results support applying the blue correction to stars observed predominantly in ungated WC1 (Section~\ref{sec:domain_rules}).

In binaries, orbital motion also shifts the photocenter over time.
We next test whether the correction still improves predictions when we fit a Keplerian orbit.

%% file: sections/04_validation.tex
\section{Validation with DR4 Binaries and Injected Orbits}
\label{sec:validation}

A Keplerian fit can absorb part of a chromatic shift, so smaller residuals need not imply a more accurate orbit.
We therefore tested the correction in two complementary ways.
For \gaia\ DR4 binaries, we evaluated how well the fitted orbits predicted withheld observations. We then used the full time series to measure changes in orbital parameters and fit quality (Sections~\ref{sec:binary_cv} and~\ref{sec:binary_quality}).
To measure recovery rates and parameter errors directly, we injected known orbital signals into the single-star observations from Section~\ref{sec:single_star_validation} (Section~\ref{sec:blind_injections}).

\subsection{Orbit Fitting and Blind Period Searches}
\label{sec:kepmodel_protocol}

We fitted both the DR4 binaries and the injected orbits with the public \texttt{kepmodel} package v1.0.9 \citep{Delisle2022}.
For each binary or injection, all three treatments of chromaticity (Section~\ref{sec:tpl_form}) used the same transits and input uncertainties.
Using our uncorrected refit (Raw) as the baseline isolates the effect of the correction from differences between our solver and the \gaia\ DR4 processing pipeline \citep{Arenou2026}.

Each fit included five astrometric parameters and seven Keplerian elements.
Static added one color coefficient per star, bringing the total to 13.
For Template, we subtracted the calibrated offset from each transit position before fitting, leaving the same 12 free parameters as in Raw.

We searched for the orbital period $P$ independently for each model, without using the published or injected period.
In each round of cross-validation, the search used only the transits in the training folds.
The astrometric periodogram covered periods of $10$--$3{,}000$ days on a uniform frequency grid with spacing $1/(10T)$, where $T$ is the time span of the observations used in that fit.
We used the strongest peak to initialize $P$ and then refined it jointly with the other orbital and astrometric parameters.
We restricted the eccentricity to $0 \leq e \leq 0.95$.
If the fit reached $e=0$, we restarted the optimizer once from an equivalent representation of the circular orbit.

To account for excess scatter in the along-scan positions, we estimated a single astrometric jitter term $j$ for each fit.
Following \gaia\ conventions \citep{Halbwachs2023,Arenou2026}, we alternated between refitting the orbit and adjusting $j$ to satisfy
\begin{equation}
  \sum_{i=1}^{N} \frac{r_i^2}{\sigma_i^2 + j^2}
  = d\left(1-\frac{2}{9d}\right)^3,
  \label{eq:orbital_jitter}
\end{equation}
where $r_i$ and $\sigma_i$ are the along-scan residual and input uncertainty for transit $i$.
For $N$ transits, the number of degrees of freedom is $d=N-12$ for Raw and Template and $d=N-13$ for Static.
We set $j=0$ if the sum without jitter was already at or below the target value.

We computed $\gof$ from the final residuals using the input uncertainties alone, applying the Wilson--Hilferty transformation \citep{WilsonHilferty1931} to $\sum_i (r_i/\sigma_i)^2$.
For fits to the full time series, we used the effective uncertainties $\sqrt{\sigma_i^2+j^2}$ and the analytic derivatives from \texttt{nsstools-dr4} to compute the formal covariance matrix.
This matrix gives the formal uncertainty $\sigma_{a_0}$ in the photocenter semimajor axis and, for Static, accounts for correlations with the fitted color coefficient.

\subsection{Predicting Along-Scan Positions of DR4 Binaries}
\label{sec:binary_cv}

\begin{figure*}[tbp]
  \centering
  \includegraphics[width=\textwidth]{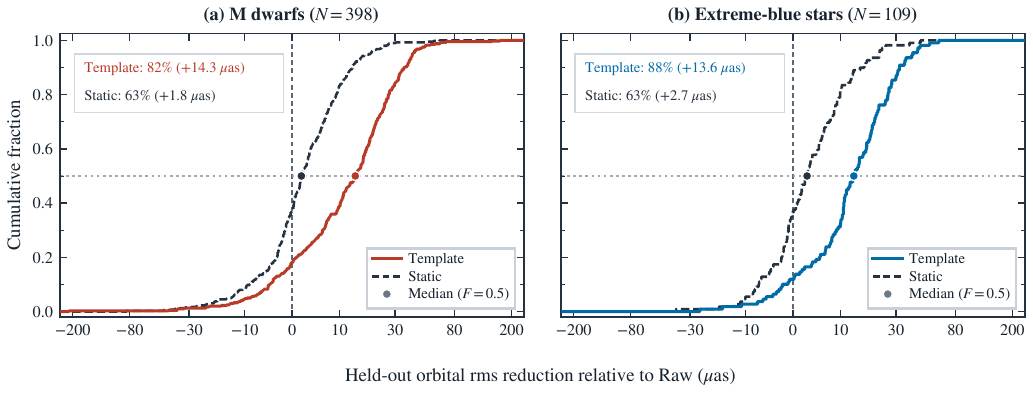}
  \caption{Cumulative distributions of the reduction in rms prediction error for (a)~$398$ M-dwarf binaries and (b)~$109$ extreme-blue binaries.
  For each system, we subtract the held-out rms of Template (solid lines) or Static (dashed lines) from that of Raw.
  Positive values indicate better predictions.
  Dots mark the medians, and the percentages give the fraction of systems with positive reductions.
  The horizontal axis uses an asinh scale.}
  \label{fig:binary_cv}
\end{figure*}

Our primary sample comprised $507$ binaries ($398$ M~dwarfs and $109$ extreme-blue systems) with standard \gaia\ DR4 \texttt{Orbital} solutions.
None of these systems contributed to the template calibration.
We selected binaries within the effective wavenumber and primary $G$ ranges in Table~\ref{tab:domain_config} and required $\ipdmp=0$.
We imposed no cuts on the published $\gof$ or orbital significance.\footnote{We used $\nueff$ from \texttt{AllSource\allowbreak Astrometry} for selection and the value for each transit to evaluate the template. We also required an NSS parallax above $1\,\mas$ and $\mg>7.5$ for M~dwarfs, and $\bprp<-0.10$ for extreme-blue binaries.}

Among the M-dwarf binaries, $27{,}396$ had published periods of $10$--$3{,}000$ days and no additional catalog risk flags.
To cover the full range of color and magnitude, we drew a stratified random sample of $400$ systems, dividing each of the six wavenumber bins in Figure~\ref{fig:holdout_color}(a) into three $G$ intervals.
Two systems lacked observation masks matching their published \texttt{Orbital} solutions, leaving $398$ for validation.
Of the $114$ extreme-blue binaries that met our selection criteria across the sky, we included all $109$ without additional risk flags in the primary sample.

For each binary, we retained the transits and CCD measurements used in its published NSS solution (Section~\ref{sec:data_sources}).
To keep closely spaced transits together, we sorted them by barycentric arrival time and started a new group whenever the gap between consecutive transits exceeded four days.
We assigned successive groups cyclically to five folds.
In each round, we fitted all three models to the same four folds and predicted the along-scan positions in the fifth.

Each model produced five-fold predictions for all $507$ binaries.
As in Section~\ref{sec:single_star_validation}, we pooled the prediction residuals from all five folds to compute one unweighted rms per system for each model.
We calculated the reduction relative to Raw for each binary and gave each system equal weight when summarizing the results.

The templates calibrated on single stars also improved predictions for binaries (Figure~\ref{fig:binary_cv}).
Template reduced the held-out rms relative to Raw for $82\%$ of the M-dwarf binaries and $88\%$ of the extreme-blue binaries.
The median reductions were similar in the two samples, at $14.3$ and $13.6\,\uas$, respectively.
With Static, the corresponding median reductions were only $1.8$ and $2.7\,\uas$.

We also tested the correction on brighter M-dwarf binaries ($9.5 \le G < 13.05$) and on single-lined spectroscopic binaries (\texttt{SB1}) with M-dwarf primaries (Table~\ref{tab:binary_summary}).
Of the $98$ brighter systems, $97$ had complete five-fold predictions, and Template reduced the rms relative to Raw for $75$ of them.
For the spectroscopic binaries, we fitted the astrometry alone, without using radial velocities or imposing a spectroscopic period.
Template improved the predictions for $111$ of these $112$ systems.

To see how the correction affects the inferred orbits, we next fit the full time series.

\subsection{Changes in Orbital Solutions and Fit Quality}
\label{sec:binary_quality}

\begin{figure*}[!t]
  \centering
  \includegraphics[width=\textwidth]{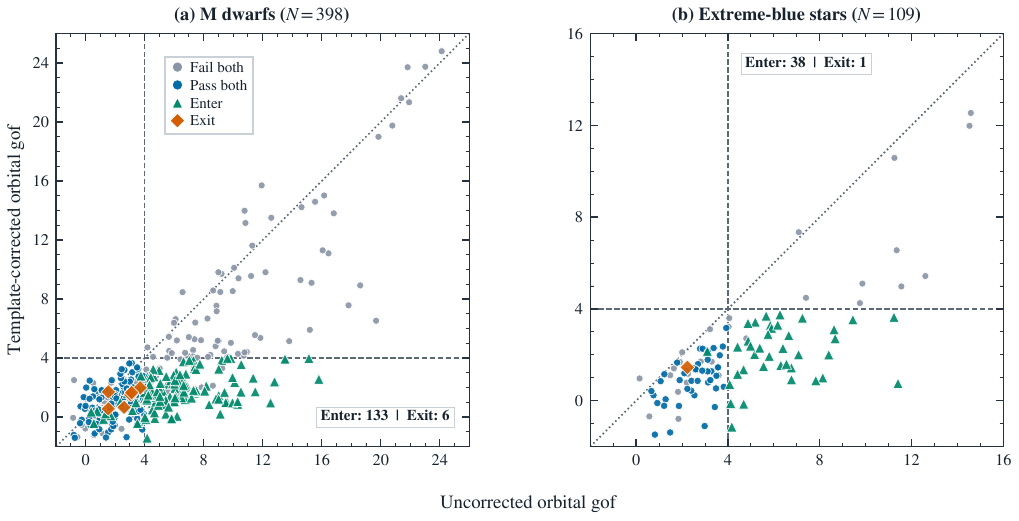}
  \caption{Orbital $\gof$ from fits to the full time series for the same binaries as in Figure~\ref{fig:binary_cv}, with (a)~$398$ M-dwarf binaries and (b)~$109$ extreme-blue binaries.
  Each point compares Raw (horizontal axis) with Template (vertical axis). Points below the dotted line have lower $\gof$ after correction.
  Dashed lines mark $\gof=4$.
  The symbols indicate which fits meet both criteria, $\gof<4$ and $a_0/\sigma_{a_0}>10$.
  Blue circles indicate that both fits qualify, and gray circles that neither qualifies.
  Triangles mark systems that qualify only with Template (Enter), and diamonds those that qualify only with Raw (Exit).}
  \label{fig:binary_gof}
\end{figure*}

For $503$ of the $507$ primary binaries, the Raw fits reproduced both the published DR4 period $P$ and the photocenter semimajor axis $a_0$ to within $1\%$.
The fitted periods and semimajor axes generally changed little after correction.
Across the primary sample, the median absolute fractional changes from Raw to Template were $0.15\%$ in $P$ and $1.06\%$ in $a_0$.

The effect on the residual scatter was more pronounced.
Most points lie below the line of equality in both panels of Figure~\ref{fig:binary_gof}, with $450$ binaries showing a decrease in $\gof$.
The median $\gof$ fell from $4.00$ to $1.66$, and the median fitted jitter decreased from $68.3$ to $40.3\,\uas$.
For $374$ binaries, the formal uncertainties in $P$, $a_0$, and eccentricity $e$ all decreased.

The number of binaries satisfying both $\gof<4$ and $a_0/\sigma_{a_0}>10$ rose from $187$ with Raw to $351$ with Template (Table~\ref{tab:binary_summary}).
Of the $171$ binaries that met both criteria only after correction, $167$ also had a lower held-out rms in cross-validation (Figure~\ref{fig:binary_cv}).

Seven binaries no longer met both criteria after correction.
All seven retained $\gof<4$, but their semimajor-axis significance fell below $10$.
In five of these systems, the period fitted with Template exceeded the observing baseline and was strongly correlated with $a_0$.
For all five, the formal uncertainty in $a_0$ increased even as the held-out rms decreased.

\begin{table*}[tbp]
  \caption{Cross-Validation and Orbital Fit Results for \gaia\ DR4 Binaries}
  \label{tab:binary_summary}
  \centering
  \scriptsize
  \setlength{\tabcolsep}{1.5pt}
  \begin{tabular*}{\textwidth}{@{\extracolsep{\fill}}l c rrr r r rrr c c@{}}
    \toprule
    & & \multicolumn{3}{c}{Median CV rms ($\uas$)} & \multicolumn{2}{c}{Median CV rms reduction ($\uas$)} & \multicolumn{3}{c}{Full-series median $\gof$} & \multicolumn{2}{c}{Fit criteria\tnm{a}} \\
    \cmidrule(lr){3-5}\cmidrule(lr){6-7}\cmidrule(lr){8-10}\cmidrule(lr){11-12}
    Sample & $N_{\mathrm{CV}}/N_{\mathrm{full}}$ & Raw & Static & Template & $\mathrm{Raw}-\mathrm{Template}$ & $\mathrm{Static}-\mathrm{Template}$ & Raw & Static & Template & Pass (R\,/\,S\,/\,T) & Enter\,/\,Exit \\
    \midrule
    \multicolumn{12}{@{}l}{\emph{Primary sample ($N=507$, Figures~\ref{fig:binary_cv} and~\ref{fig:binary_gof})}} \\
    M~dwarfs & $398/398$ & $118.47$ & $116.24$ & $103.44$ & $+14.30$ ($326/398$) & $+11.33$ & $4.10$ & $3.04$ & $1.69$ & $143\,/\,177\,/\,270$ & $133\,/\,6$ \\
    Extreme-blue & $109/109$ & $114.93$ & $114.31$ & $100.25$ & $+13.61$ ($96/109$) & $+10.26$ & $3.60$ & $2.92$ & $1.50$ & $44\,/\,54\,/\,81$ & $38\,/\,1$ \\
    \midrule
    \multicolumn{12}{@{}l}{\emph{Auxiliary samples}} \\
    Bright M~dwarfs & $97/98$\tnm{b} & $82.97$ & $71.12$ & $64.00$ & $+11.06$ ($75/97$) & $+5.52$ & $12.08$ & $9.01$ & $5.38$ & $3\,/\,11\,/\,35$ & $32\,/\,0$ \\
    M-dwarf \texttt{SB1}s & $112/112$ & $76.22$ & $69.34$ & $50.41$ & $+22.97$ ($111/112$) & $+16.90$ & $10.48$ & $7.38$ & $2.65$ & $6\,/\,20\,/\,80$ & $74\,/\,0$ \\
    \bottomrule
  \end{tabular*}
  \tabnotes{\textwidth}{\textbf{Notes.} $N_{\mathrm{CV}}$ and $N_{\mathrm{full}}$ count binaries with complete five-fold cross-validation (CV) results and full-series fits, respectively, for all three models.
  We computed the differences in held-out rms for each binary before taking the median. Parentheses give the fraction with lower rms for Template than for Raw.
  \tnm{a}For Raw, Static, and Template (R\,/\,S\,/\,T), Pass counts full-series fits satisfying both $\gof<4$ and $a_0/\sigma_{a_0}>10$.
  Enter counts systems that pass with Template but fail with Raw. Exit counts the reverse.
  \tnm{b}For one bright M~dwarf, the Raw fit did not converge in one fold.}
\end{table*}

The extent of the improvement varied even among binaries with similar initial $\gof$.
For PG~2223$+$143, $\gof$ fell from $11.41$ to $0.76$. For LAMOST~J044847.21$-$040016.9, it remained high at $5.43$ despite a decrease from $12.60$.
In the bright M-dwarf sample, systems with greater scatter among CCD measurements within a transit tended to have larger residuals after correction.

The inferred eccentricity and photocentric mass function were more sensitive to the correction in systems with smaller photocenter orbits.
We computed the photocentric mass function for each refit (Section~\ref{sec:data_products}) using
\begin{equation}
  \frac{f_{\mathrm{ph}}}{M_\odot} = \frac{(a_0/\varpi)^3}{P_{\mathrm{yr}}^2},
  \label{eq:photocentric_mass_function}
\end{equation}
where $a_0$ and $\varpi$ are in the same angular units and $P_{\mathrm{yr}}$ is the period in years.
Combining the two primary color samples, we grouped the binaries by the semimajor axis from the Raw fit.
For the $251$ binaries with $a_{0,\mathrm{raw}}\geq1\,\mas$, the median absolute change in $e$ was $0.007$, and the median absolute fractional change in $f_{\mathrm{ph}}$ relative to Raw was $1.4\%$.
For the $27$ binaries with $a_{0,\mathrm{raw}}<250\,\uas$, the corresponding changes were $0.055$ and $12.7\%$.

The magnitude of these changes alone does not establish which fit is more accurate.
To test whether the correction brings the fitted parameters closer to their true values, we next turn to injected orbits.

\subsection{Recovery of Injected Orbits}
\label{sec:blind_injections}

We injected synthetic orbits into the observations of the $1{,}654$ single stars in Figure~\ref{fig:holdout_color} (Section~\ref{sec:single_star_validation}).
We used \texttt{nsstools-dr4} to compute the along-scan displacements at the actual transit times and scan angles.
Adding these displacements directly to the measured positions preserved the original measurement noise and residual chromaticity.

For each star, we generated four orbits with isotropic orientations and uniformly distributed mean anomalies at J2017.5.
We drew periods from a log-uniform distribution between $100$ and $1{,}200$ days and eccentricities from a uniform distribution between $0.05$ and $0.35$.
Scaling each orbit to six photocenter semimajor axes from $100$ to $1{,}000\,\uas$ gave $39{,}696$ injections.
For each injection, we searched for the period independently with Raw, Static, and Template (Section~\ref{sec:kepmodel_protocol}).

\begin{figure*}[!t]
  \centering
  \includegraphics[width=\textwidth]{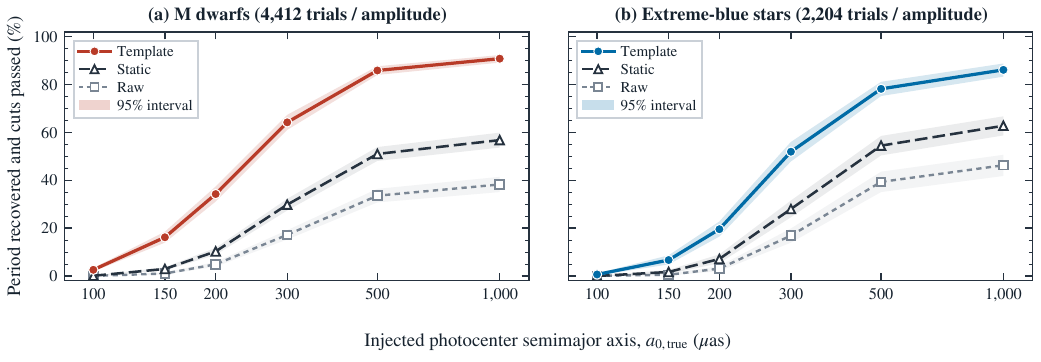}
  \caption{Joint recovery rate as a function of injected photocenter semimajor axis for (a)~M~dwarfs and (b)~extreme-blue stars.
  Each point gives the percentage of all injections at that amplitude with a period error below $10\%$, $\gof<4$, and $a_0/\sigma_{a_0}>10$.
  Failed fits count as nonrecoveries.
  Shading shows pointwise $95\%$ intervals from $10{,}000$ bootstrap resamples of HEALPix L2 sky cells. Each draw kept all trials and methods for a given cell together, with the templates and injected orbits fixed.}
  \label{fig:inj_recovery}
\end{figure*}

We counted the period as recovered if the fit converged, the weighted Jacobian had full column rank, and $|P_{\mathrm{fit}}/P_{\mathrm{true}}-1|<0.10$.
Joint recovery also required $\gof<4$ and $a_0/\sigma_{a_0}>10$ (Section~\ref{sec:binary_quality}).
Template yielded the highest joint recovery rate at every amplitude in both populations (Figure~\ref{fig:inj_recovery}).
At $100$--$200\,\uas$, most fits still fell short of the significance criterion.
At $1{,}000\,\uas$, joint recovery with Template reached about $86\%$--$91\%$ across the two samples.

At $300\,\uas$, joint recovery rose from $17.2\%$ with Raw to $64.2\%$ with Template for M~dwarfs and from $16.9\%$ to $52.0\%$ for extreme-blue stars.
Static produced smaller gains (Table~\ref{tab:injection_summary}).
At this amplitude, Raw recovered the period alone in about $98\%$ of all trials.
We examined the additional joint recoveries obtained by switching from Raw to Template.
In each population, Raw had already found the period in more than $99\%$ of these trials.
The gain thus came mainly from better fits and higher semimajor-axis significance.

\begin{table*}[tbp]
  \caption{Recovery Rates and Parameter Errors for Injected Orbits}
  \label{tab:injection_summary}
  \centering
  \scriptsize
  \setlength{\tabcolsep}{3.5pt}
  \begin{tabular*}{\textwidth}{@{\extracolsep{\fill}}r rrr r rrr rrr@{}}
    \toprule
    & \multicolumn{3}{c}{Joint recovery rate (\%)\tnm{a}} & \multicolumn{1}{c}{Period recovered} & \multicolumn{3}{c}{Median $|\hat{a}_0/a_{0,\mathrm{true}}-1|$ (\%)\tnm{b}} & \multicolumn{3}{c}{Median $|\hat{e}-e_{\mathrm{true}}|$\tnm{b}} \\
    \cmidrule(lr){2-4}\cmidrule(lr){6-8}\cmidrule(lr){9-11}
    $a_{0,\mathrm{true}}$ ($\uas$) & Raw & Static & Template & \multicolumn{1}{c}{by all three (\%)\tnm{b}} & Raw & Static & Template & Raw & Static & Template \\
    \midrule
    \multicolumn{11}{@{}l}{\emph{M~dwarfs ($1{,}103$ stars, $4{,}412$ trials per amplitude)}} \\
    $100$ & $0.02$ & $0.09$ & $2.58$ & $51.3$ & $51.88$ & $58.42$ & $30.41$ & $0.4226$ & $0.4562$ & $0.2892$ \\
    $150$ & $1.04$ & $2.95$ & $16.18$ & $79.6$ & $21.01$ & $22.99$ & $14.93$ & $0.2269$ & $0.2606$ & $0.1834$ \\
    $200$ & $4.87$ & $10.27$ & $34.25$ & $91.5$ & $12.31$ & $12.80$ & $9.27$ & $0.1551$ & $0.1704$ & $0.1251$ \\
    $300$ & $17.20$ & $29.83$ & $64.23$ & $98.1$ & $6.53$ & $6.92$ & $5.36$ & $0.0935$ & $0.1017$ & $0.0815$ \\
    $500$ & $33.57$ & $51.02$ & $85.90$ & $99.5$ & $3.48$ & $3.71$ & $2.99$ & $0.0543$ & $0.0563$ & $0.0467$ \\
    $1{,}000$ & $38.26$ & $56.80$ & $90.84$ & $99.9$ & $1.64$ & $1.77$ & $1.47$ & $0.0267$ & $0.0277$ & $0.0231$ \\
    \midrule
    \multicolumn{11}{@{}l}{\emph{Extreme-blue stars without a Magellanic Cloud membership flag ($551$ stars, $2{,}204$ trials per amplitude)}} \\
    $100$ & $0.05$ & $0.00$ & $0.64$ & $43.0$ & $85.90$ & $71.03$ & $48.47$ & $0.5947$ & $0.4811$ & $0.3665$ \\
    $150$ & $0.50$ & $1.68$ & $6.67$ & $73.8$ & $32.16$ & $27.91$ & $20.65$ & $0.3145$ & $0.2854$ & $0.2265$ \\
    $200$ & $3.09$ & $7.12$ & $19.56$ & $88.6$ & $16.46$ & $15.32$ & $11.92$ & $0.2017$ & $0.1922$ & $0.1543$ \\
    $300$ & $16.88$ & $27.99$ & $51.95$ & $96.7$ & $8.20$ & $7.87$ & $6.55$ & $0.1137$ & $0.1093$ & $0.0945$ \\
    $500$ & $39.34$ & $54.49$ & $78.22$ & $99.1$ & $4.30$ & $4.08$ & $3.52$ & $0.0613$ & $0.0607$ & $0.0539$ \\
    $1{,}000$ & $46.28$ & $62.79$ & $86.16$ & $99.9$ & $1.96$ & $1.89$ & $1.67$ & $0.0297$ & $0.0295$ & $0.0270$ \\
    \bottomrule
  \end{tabular*}
  \tabnotes{\textwidth}{\tnm{a}Joint recovery is the fraction of all trials at each amplitude that recovered the period to within $10\%$ and met both fit criteria (Figure~\ref{fig:inj_recovery}).
  \tnm{b}The fifth column gives the fraction of all trials in which Raw, Static, and Template each recovered the period. We computed all six error medians on these same trials, regardless of fit quality (Figure~\ref{fig:inj_errors}).}
\end{table*}

We next examined how accurately the fits recovered the size and shape of the photocenter orbit.
To compare the methods on the same injections, we retained trials in which all three recovered the period, regardless of $\gof$ or semimajor-axis significance.

\begin{figure*}[!t]
  \centering
  \includegraphics[width=\textwidth]{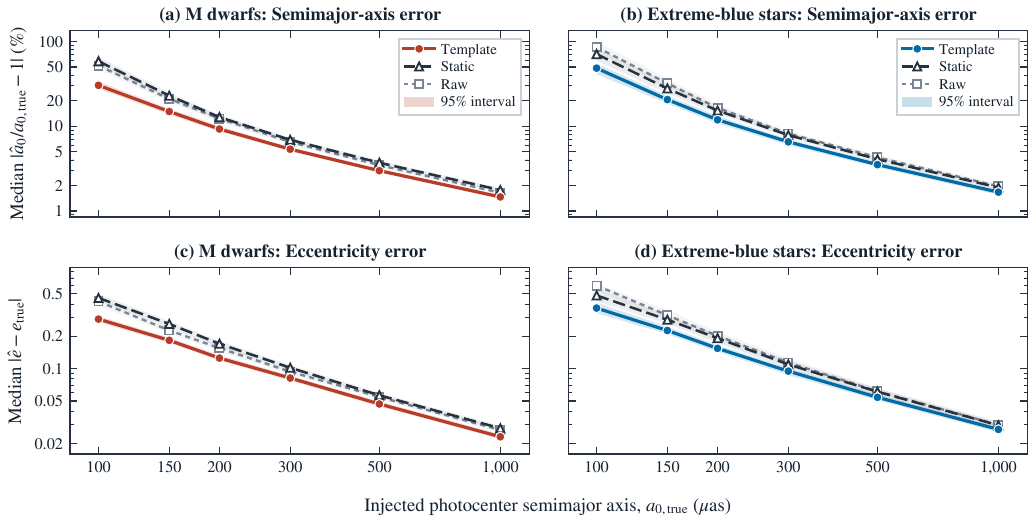}
  \caption{Errors in the recovered orbital parameters for M~dwarfs (left) and extreme-blue stars (right).
  The upper panels (a, b) show the median absolute fractional error in $a_0$ as a percentage. The lower panels (c, d) show the median absolute error in $e$.
  At each amplitude, we include only trials in which all three methods recovered the period (Table~\ref{tab:injection_summary}), regardless of $\gof$ or $a_0/\sigma_{a_0}$.
  Both axes are logarithmic. Symbols and shading follow Figure~\ref{fig:inj_recovery}.}
  \label{fig:inj_errors}
\end{figure*}

In both populations, Template yielded the smallest median errors in $a_0$ and $e$ at every amplitude (Figure~\ref{fig:inj_errors}).
For M~dwarfs, Static gave slightly larger median errors than Raw in both parameters.
At $300\,\uas$, Template reduced the median absolute fractional error in $a_0$ by about one-fifth relative to Raw in both samples.
The median absolute error in $e$ with Template was below $0.1$ in each sample.
Across the six amplitudes and two populations, the formal $1\sigma$ intervals for $a_0$ contained the injected value in $68.5\%$--$73.0\%$ of the Template fits in this subset.

At $100\,\uas$, all three methods recovered the period in only $51\%$ of the M-dwarf trials and $43\%$ of the extreme-blue trials.
Even in these trials, Template tended to overestimate the semimajor axis, with median fitted values of $130$ and $148\,\uas$, respectively.
Across both samples, about one-quarter of these Template fits reached or approached the upper eccentricity bound of $0.95$.

In $17$ of the $39{,}696$ injections, Template met both fit criteria at an incorrect period. This occurred eight times with Raw and nine times with Static.
We counted these as nonrecoveries.
We also repeated the searches on all $1{,}654$ stars without injecting a signal.
In all three searches, the same extreme-blue star was the only source to meet both criteria.

%% file: sections/05_software_products.tex
\section{Software and Data Products}
\label{sec:software_release}\label{sec:software_products}

With our Python package, users can apply the templates from Section~\ref{sec:templates} to \gaia\ DR4 epoch astrometry for individual sources.
For the binaries studied here, we also provide catalogs of orbits fitted before and after correction.

\subsection{Software Interface and Usage}
\label{sec:software_api}

The \texttt{gaia\_\allowbreak chromaticity} package reads \gaia\ DR4 epoch astrometry and the corresponding catalog data.
For each eligible transit, it averages the CCD measurements with inverse-variance weights and subtracts the predicted chromatic offset from the mean AL position.
Users can also supply their own transit means.

\noindent\begin{minipage}[t]{\columnwidth}
We illustrate the procedure with the extreme-blue binary PG~2223$+$143.
The software distribution includes the original \gaia\ files for this system and instructions for running the example with the optional epoch readers.
\begin{lstlisting}
import gaia_chromaticity as gc
res = gc.correct_epoch_from_files(
    "EPOCH_ASTROMETRY.xml", module="blue",
    source_id="2732982626402453888",
    gaia_source_csv="gaia_source.csv",
    nss_csv="nss_two_body_orbit.csv",
    nss_flags="EPOCH_FLAGS_NSS.xml",
    nss_solution_type="Orbital")
print(res.mode, len(res.transit_id), sum(res.n_ccd))
t = res.t_bary_j2017p5_d
al, sigma = res.al_corrected_mas, res.sigma_al_mas
\end{lstlisting}
\end{minipage}

\noindent The NSS flags select the $63$ transits used in the published orbital solution.
The returned status, \texttt{apply}, indicates that the software has corrected the AL positions (Table~\ref{tab:domain}).

The software evaluates the template using the spacecraft reception time, the effective wavenumber, and the geometry decoded from the 64-bit transit identifier (Section~\ref{sec:data_sources}).
For subsequent orbit fitting, it returns the original and corrected AL positions, their uncertainties, barycentric arrival times, and scan geometry.

\subsection{Domain of Applicability}
\label{sec:domain_rules}

We calibrated both templates on ungated WC1 transits.
The correction also improved predictions for most of the brighter M~dwarfs tested in Sections~\ref{sec:single_star_validation} and~\ref{sec:binary_cv}.
Some bright binaries with large scatter among CCD measurements within a transit still showed substantial residuals after correction (Section~\ref{sec:binary_quality}).
The software therefore issues a warning when correcting bright M~dwarfs.

For extreme-blue stars, the inter-FoV offset changes sharply near $G=13$ (Figure~\ref{fig:timeseries}(b)).
The mixed-mode tests in Section~\ref{sec:single_star_validation} did not include brighter stars, so we retain the calibrated range of $13.0 \le G \le 15.8$.

Table~\ref{tab:domain} summarizes the criteria for each status.
The software applies the correction in both \texttt{apply} and \texttt{apply\_warning} modes.
In \texttt{diagnostic\_only} and \texttt{rejected} modes, it returns the original AL positions.

\begin{table*}[tbp]
  \caption{Applicability of the Chromaticity Templates}
  \label{tab:domain}
  \centering
  \footnotesize
  \renewcommand{\arraystretch}{1.08}
  \setlength{\tabcolsep}{3.0pt}
  \begin{tabular*}{\textwidth}{@{\extracolsep{\fill}}l l >{\raggedright\arraybackslash}p{11.1cm}@{}}
    \toprule
    Targets & Status & Criteria \\
    \midrule
    M~dwarfs & \texttt{apply} & $1.22 \le \nueff < 1.35\,\ums$, $13.05 \le G \le 15.8$, $\mg > 7.5$, $\varpi > 1\,\mas$. At least one valid transit is WC1. \\
    M~dwarfs (transfer) & \texttt{apply\_warning} & Same color, absolute magnitude, and parallax limits. Either $9.5 \le G < 13.05$ or $13.05 \le G \le 15.8$ with no valid WC1 transits. \\
    Extreme-blue stars & \texttt{apply} & $1.77 \le \nueff < 1.90\,\ums$, $13.0 \le G \le 15.8$, $\bprp < -0.10$. At least $80\%$ of valid transits are WC1 and at most $25\%$ have clipped phase $\tau$. \\
    \midrule
    Either sample & \texttt{diagnostic\_only} & Outside the ranges above, insufficient transit coverage, or a catalog risk flag set by the user. \\
    Either sample & \texttt{rejected} & Missing or nonzero $\ipdmp$, duplicate identifiers among selected transits, missing or nonfinite effective wavenumbers, or a single wavenumber supplied for a binary. \\
    \bottomrule
  \end{tabular*}
  \tabnotes{\textwidth}{\textbf{Note.} By default, the software requires $\ipdmp = 0$ and at least six distinct valid transits in G02--G32 for both samples. WC1 criteria apply only when window classes are available. Performance below the calibration minimum of $35$ transits has not been statistically validated.}
\end{table*}

Binaries require an effective wavenumber for each transit (Section~\ref{sec:binary_cv}).
For single stars and binaries alike, a single eligible transit outside the calibrated wavenumber range leaves the entire time series uncorrected.
Population studies spanning a color boundary should account for the resulting mix of corrected and uncorrected sources.

\subsection{Binary Orbit Catalogs and Reproducibility Archive}
\label{sec:data_products}

Our two machine-readable catalogs list the published DR4 orbital parameters for $732$ binaries alongside our uncorrected (Raw) and corrected (Template) refits.
To isolate the effect of the chromaticity correction, we use the same transits and fitting procedure for both refits.
Both rely on astrometry alone, even when the published DR4 solution includes spectroscopic constraints.

The blue catalog covers all $114$ systems across the sky that meet our extreme-blue selection criteria and have a standard DR4 \texttt{Orbital} solution.
The red catalog contains $618$ M~dwarfs selected for validation and spectroscopic comparison.
Together, the catalogs include the $507$ primary binaries and both auxiliary samples from Section~\ref{sec:binary_cv} (bright M~dwarfs and \texttt{SB1}s).
Five binaries belong to two samples and appear only once in the catalogs.
We include $20$ additional systems with catalog risk flags for diagnostic use only.

For the six systems in Table~\ref{tab:binary_catalog_sample}, the correction reduces $\gof$, fitted jitter, and held-out rms.
Changes in the fitted orbital parameters vary from system to system.
For example, the fitted eccentricity decreases for the third extreme-blue binary but increases for the bright M~dwarf listed last.

For PG~2223$+$143 (the first system in the table), the fitted photocenter semimajor axis $a_0$ changes little, while its formal uncertainty falls by more than half.
The bright M~dwarf has a lower held-out rms after correction, yet its formal uncertainty in $a_0$ increases.
Across both catalogs, the formal uncertainties in $P$, $a_0$, and $e$ all decrease for $567$ of the $732$ binaries ($77.5\%$).

\begin{table*}[tbp]
  \caption{Published and Refitted Orbital Solutions for Six \gaia\ DR4 Binaries}
  \label{tab:binary_catalog_sample}
  \centering
  \scriptsize
  \renewcommand{\arraystretch}{1.00}
  \setlength{\tabcolsep}{2pt}
  \begin{tabular*}{\textwidth}{@{\extracolsep{\fill}}l l l *{3}{r@{\extracolsep{0pt}}l@{\extracolsep{\fill}\hspace{2\tabcolsep}}}r r r@{}}
    \toprule
    \gaia\ DR4 \texttt{source\_id} & Sample & Solution & \multicolumn{2}{c}{$P$ (d)} & \multicolumn{2}{c}{$a_0$ ($\mas$)} & \multicolumn{2}{c}{$e$} & $\gof$ & Jitter ($\uas$) & CV rms ($\uas$) \\
    \midrule
    \texttt{2732982626402453888} & Blue primary & DR4 & $621.06$ & ${}\pm 7.22$ & $0.562$ & ${}\pm 0.045$ & $0.095$ & ${}\pm 0.106$ & $11.41$ & $108.5$ & \nodata \\
     &  & Raw & $621.06$ & ${}\pm 7.22$ & $0.562$ & ${}\pm 0.045$ & $0.095$ & ${}\pm 0.106$ & $11.41$ & $108.5$ & $120.2$ \\
     &  & Template & $621.54$ & ${}\pm 3.37$ & $0.563$ & ${}\pm 0.021$ & $0.084$ & ${}\pm 0.052$ & $0.76$ & $21.0$ & $59.0$ \\
    \addlinespace[3pt]
    \texttt{3200857538788110080} & Blue primary & DR4 & $98.384$ & ${}\pm 0.144$ & $0.423$ & ${}\pm 0.034$ & $0.207$ & ${}\pm 0.122$ & $12.60$ & $78.6$ & \nodata \\
     &  & Raw & $98.384$ & ${}\pm 0.144$ & $0.423$ & ${}\pm 0.034$ & $0.206$ & ${}\pm 0.122$ & $12.60$ & $78.6$ & $109.3$ \\
     &  & Template & $98.401$ & ${}\pm 0.089$ & $0.420$ & ${}\pm 0.023$ & $0.094$ & ${}\pm 0.077$ & $5.43$ & $43.6$ & $65.9$ \\
    \addlinespace[3pt]
    \texttt{5840975310048401152} & Blue primary & DR4 & $22.008$ & ${}\pm 0.014$ & $0.150$ & ${}\pm 0.028$ & $0.471$ & ${}\pm 0.222$ & $4.80$ & $48.7$ & \nodata \\
     &  & Raw & $22.008$ & ${}\pm 0.014$ & $0.150$ & ${}\pm 0.028$ & $0.471$ & ${}\pm 0.222$ & $4.80$ & $48.7$ & $76.4$ \\
     &  & Template & $22.028$ & ${}\pm 0.012$ & $0.145$ & ${}\pm 0.015$ & $0.155$ & ${}\pm 0.189$ & $2.71$ & $34.7$ & $64.3$ \\
    \midrule
    \texttt{2259699048817216256} & Red primary & DR4 & $499.44$ & ${}\pm 4.21$ & $0.229$ & ${}\pm 0.017$ & $0.141$ & ${}\pm 0.123$ & $6.05$ & $45.7$ & \nodata \\
     &  & Raw & $499.44$ & ${}\pm 4.21$ & $0.229$ & ${}\pm 0.017$ & $0.141$ & ${}\pm 0.123$ & $6.05$ & $45.7$ & $63.2$ \\
     &  & Template & $501.99$ & ${}\pm 2.69$ & $0.246$ & ${}\pm 0.012$ & $0.098$ & ${}\pm 0.071$ & $1.32$ & $18.6$ & $46.6$ \\
    \addlinespace[3pt]
    \texttt{5567479386122453632} & Red primary & DR4 & $517.09$ & ${}\pm 0.72$ & $2.173$ & ${}\pm 0.025$ & $0.241$ & ${}\pm 0.018$ & $6.25$ & $62.8$ & \nodata \\
     &  & Raw & $517.09$ & ${}\pm 0.72$ & $2.173$ & ${}\pm 0.025$ & $0.241$ & ${}\pm 0.018$ & $6.25$ & $62.8$ & $87.4$ \\
     &  & Template & $517.19$ & ${}\pm 0.54$ & $2.180$ & ${}\pm 0.019$ & $0.252$ & ${}\pm 0.013$ & $2.46$ & $35.4$ & $67.3$ \\
    \addlinespace[3pt]
    \texttt{5561433137323912960} & Bright red & DR4 & $131.99$ & ${}\pm 0.18$ & $0.462$ & ${}\pm 0.033$ & $0.660$ & ${}\pm 0.072$ & $8.39$ & $46.8$ & \nodata \\
     &  & Raw & $131.99$ & ${}\pm 0.18$ & $0.462$ & ${}\pm 0.033$ & $0.660$ & ${}\pm 0.072$ & $8.39$ & $46.8$ & $61.4$ \\
     &  & Template & $132.02$ & ${}\pm 0.12$ & $0.543$ & ${}\pm 0.049$ & $0.794$ & ${}\pm 0.052$ & $2.98$ & $24.8$ & $46.3$ \\
    \bottomrule
  \end{tabular*}
  \tabnotes{\textwidth}{\textbf{Note.} The first two systems are PG~2223$+$143 and LAMOST~J044847.21$-$040016.9, respectively.
  DR4 standard errors and astrometric jitter come from \texttt{NssTwoBodyOrbit}. Raw and Template uncertainties are local $1\sigma$ errors including fitted jitter. We report CV rms only for these two refits, using the same held-out transits across five folds.}
\end{table*}

A separate archive provides the data and scripts needed to reproduce the calibration, validation, and figures.
The catalog release includes a field dictionary, worked examples, and the full formal covariance matrix for each refit.
One example shows how to propagate \mbox{correlated} uncertainties in $a_0$, $\varpi$, and $P$ to the photocentric mass function using Equation~(\ref{eq:photocentric_mass_function}).

%% file: sections/06_discussion_limits.tex
\section{Astrophysical Implications and Limitations}
\label{sec:discussion}\label{sec:discussion_limits}\label{sec:disc_scale}\label{sec:disc_limits}\label{sec:disc_workflow}

A chromatic shift can exceed the uncertainty of a single transit even when it is small compared with the photocenter semimajor axis.
A shift that mainly adds scatter about a large orbit can appreciably bias the inferred size and shape of a smaller one.

For large photocenter orbits, the main benefit of the correction was often a gain in precision.
Correcting for chromaticity generally lowered both $\gof$ and the fitted jitter.
Lower jitter gives each transit more weight in the fit (Section~\ref{sec:kepmodel_protocol}) and can tighten the constraints on the orbital parameters.
Among the $251$ binaries with $a_{0,\mathrm{raw}}\geq1\,\mas$ in the combined primary sample, the median absolute fractional change in $a_0$ from Raw to Template was just $0.62\%$.
For these binaries, the median fractional reductions in the formal uncertainties of $P$, $a_0$, and $e$ ranged from $13\%$ to $15\%$ (Section~\ref{sec:binary_quality}).

At an injected semimajor axis of $300\,\uas$, most of the gain in joint recovery came from better fits to orbits for which Raw had already recovered the period (Figure~\ref{fig:inj_recovery}).
Blind recovery remained challenging at $100$--$200\,\uas$, where chromatic shifts can be comparable to the orbital signal.
Among trials in which Raw, Static, and Template all recovered the period, Template yielded smaller median errors in both $a_0$ and $e$ than Raw (Figure~\ref{fig:inj_errors}).
Even in this subset, the corrected fits tended to overestimate $a_0$ at $100\,\uas$.

The photocentric mass function is particularly sensitive to changes in $a_0$ because $f_{\mathrm{ph}}\propto a_0^3$ at fixed period and parallax (Equation~(\ref{eq:photocentric_mass_function})).
The paired refits of real binaries illustrate this sensitivity.
For the $27$ primary binaries with $a_{0,\mathrm{raw}}<250\,\uas$ (Section~\ref{sec:binary_quality}), the median absolute fractional change from Raw to Template was $4.2\%$ in $a_0$ and $12.7\%$ in $f_{\mathrm{ph}}$.

Giant planets and brown dwarfs orbiting nearby M~dwarfs can produce astrometric signals in this \mbox{amplitude} range \citep{Kervella2026,Sozzetti2026}.
Consider a Jupiter-mass planet in a $1\,\mathrm{au}$ orbit around a $0.3\,M_\odot$ star.
At $30\,\mathrm{pc}$, the photocenter semimajor axis would be about $100\,\uas$ if the planet contributes negligible $G$-band light.
When several orbital solutions fit the astrometry, an independent period from radial velocities or transit photometry can help distinguish among them.

For hot subdwarfs and hot white dwarfs, the paired refits offer a way to reassess compact-companion candidates.
Comparing Raw with Template shows how sensitive the inferred photocentric mass function is to chromaticity in each system.
A luminous cool companion can shift the combined color outside our selection range \citep{Culpan2022}.
Our color selection therefore favors systems in which the hot star dominates the optical light.
The blue catalog further requires a published DR4 \texttt{Orbital} solution.
Our validation sample contains few binaries near the wavenumber limits of the extreme-blue template.

The recovery rates in Figure~\ref{fig:inj_recovery} apply to the orbits and observing conditions sampled in our injection tests.
Estimating the completeness of the DR4 binary catalog would also require modeling the survey selection function and the \gaia\ binary processing pipeline \citep{Arenou2026}.
For individual binaries, smaller residuals do not always imply tighter orbital constraints (Table~\ref{tab:binary_catalog_sample}).
When the observations cover less than one orbit, different combinations of period and semimajor axis can fit the observed arc nearly equally well (Section~\ref{sec:binary_quality}).
Weak signals and high eccentricities can also admit multiple solutions.
The formal covariance matrix describes uncertainties around a single solution and may understate the range of plausible orbits.
The formal uncertainties in the corrected orbital parameters also omit uncertainty in the template coefficients.

The difference between M~dwarfs and AFGK stars in the fraction of binaries with high $\gof$ narrows at \mbox{$16 \le G < 20$} (Table~\ref{tab:cat_gof}).
It remains unclear whether chromatic shifts weaken in WC2 or become harder to detect as measurement noise increases.
The time-dependent offsets between the two fields of view (Figures~\ref{fig:timeseries} and~\ref{fig:intragranule}) provide an empirical benchmark for future \gaia\ \mbox{PSF/LSF} calibrations \citep{Rowell2021}.

%% file: sections/07_conclusions.tex
\section{Summary and Conclusions}
\label{sec:conclusions}

We used single-star observations to calibrate a time-dependent chromaticity correction for \gaia\ DR4.
Applying the correction to individual transits improved binary orbit fits without adding free parameters to the orbital model.

\begin{enumerate}
  \item \emph{Time-dependent chromaticity.}
  The difference in mean along-scan residuals between \gaia's two fields of view changes sign over time.
  The mean offsets for M~dwarfs and extreme-blue stars are strongly anticorrelated across calibration granules (Figure~\ref{fig:timeseries}).
  Within a granule, both can shift in the same direction by about $200\,\uas$ (Figure~\ref{fig:intragranule}).
  Reprocessing the $2{,}187$-star extreme-color subset from Figure~\ref{fig:timeseries}(a) with ESA's \texttt{gaiasupdate} \citep{Gaiasupdate2026} reproduced the Raw granule-mean offsets to within $0.09\,\uas$ rms (Pearson $r > 0.99999$ for both populations).
  We also compared five-parameter residuals for the same star observed in the two fields of view about $106.5\,\mathrm{min}$ apart.
  Across 31 granules, the median paired differences remained anticorrelated between the two color groups ($r=-0.885$), while the granule medians for the mid-color controls had an rms of $4.13\,\uas$.

  \item \emph{Calibration and single-star validation.}
  Using $10{,}773$ single stars, we fitted separate five-term templates for the two color ranges.
  Each describes how the offsets vary with time, color, and focal-plane position.
  In the primary spatial holdout sample, Template reduced the rms prediction error relative to Raw by a median of $20.1\,\uas$ for M~dwarfs and $16.7\,\uas$ for extreme-blue stars (Figure~\ref{fig:holdout_color}).
  Both gains were more than three times those with Static.

  \item \emph{Orbital predictions and precision.}
  In five-fold cross-validation, Template yielded lower rms prediction errors than Raw for $82\%$ of M-dwarf binaries and $88\%$ of extreme-blue binaries in our primary sample (Figure~\ref{fig:binary_cv}).
  In full-series fits, the correction generally reduced $\gof$ (Figure~\ref{fig:binary_gof}) and astrometric jitter.
  The formal uncertainties in $P$, $a_0$, and $e$ all decreased for $374$ of the $507$ binaries.

  \item \emph{Recovery of weak orbital signals.}
  In $39{,}696$ injection trials, we measured how often blind period searches yielded orbits that recovered the period and met our fit-quality and significance criteria (Figure~\ref{fig:inj_recovery}).
  Template improved joint recovery over Raw at every amplitude tested.
  At $300\,\uas$, the gains were $47$ percentage points for M~dwarfs and $35$ percentage points for extreme-blue stars.
  At $100$--$200\,\uas$, low semimajor-axis significance still limited joint recovery.
  We compared parameter errors only in trials in which Raw, Static, and Template all recovered the period.
  Template gave the lowest median absolute fractional error in $a_0$ and the lowest median absolute error in $e$ (Figure~\ref{fig:inj_errors}).
  Even in this subset, Template tended to overestimate $a_0$ at $100\,\uas$.
\end{enumerate}

Our open-source Python package \mbox{\texttt{gaia\_chromaticity}} corrects \gaia\ DR4 epoch astrometry transit by transit for eligible sources (Table~\ref{tab:domain}), including targets outside our catalogs.

For $732$ binaries, our two catalogs list the published DR4 solutions alongside our uncorrected and corrected refits (Section~\ref{sec:data_products}).
Comparing the refits helps researchers assess how chromaticity affects orbital parameters and photocentric mass functions, revisit companion candidates, and select targets for follow-up observations.

\section*{Data and Software Availability}
The \mbox{\texttt{gaia\_chromaticity}} v2.0.0 package is available on GitHub (\repourl) and archived on Zenodo (doi:\softwarezenodo).
The authoritative standalone binary orbit catalogs (v2.5.1, data revision 2.5), including the full formal covariance matrices for the refits, are archived on Zenodo (doi:\catalogzenodo).
The full reproducibility archive (20270101, revised 2027-01-03) will be deposited publicly upon publication and is available from the authors upon request.

%% file: sections/08_appendix.tex
\section{Calibration Boundaries, Sample Selection, and Focal-Plane Ablation}
\label{app:tables}\label{app:granules}\label{app:selection}\label{app:ablation}

Table~\ref{tab:app_granules} lists the time intervals used to calibrate both chromaticity templates.
We also examine how requiring zero astrometric excess noise affects single-star selection (Table~\ref{tab:app_excess_noise}) and how much the focal-plane terms contribute to the correction (Table~\ref{tab:app_ablation}).

\begin{table}[!ht]
  \caption{Time Boundaries of the AGIS Color Calibration Granules}
  \label{tab:app_granules}
  \centering
  \scriptsize
  \renewcommand{\arraystretch}{0.80}
  \setlength{\tabcolsep}{4.5pt}
  \begin{tabular*}{0.88\textwidth}{@{\extracolsep{\fill}}lrrr@{\hspace{24pt}}lrrr@{}}
    \toprule
    ID & Start (rev) & Stop (rev) & Duration (d) & ID & Start (rev) & Stop (rev) & Duration (d) \\
    \midrule
    G01\tnm{a} & $1389.113$ & $1424.315$ & $8.80$  & G17 & $5180.210$ & $5406.214$ & $56.50$ \\
    G02        & $1444.200$ & $1696.000$ & $62.95$ & G18 & $5409.454$ & $5658.000$ & $62.14$ \\
    G03        & $1696.000$ & $1944.452$ & $62.11$ & G19 & $5658.000$ & $5900.922$ & $60.73$ \\
    G04        & $1944.452$ & $2195.218$ & $62.69$ & G20 & $5900.922$ & $6153.911$ & $63.25$ \\
    G05        & $2195.218$ & $2322.300$ & $31.77$ & G21 & $6153.911$ & $6405.652$ & $62.94$ \\
    G06        & $2401.559$ & $2574.640$ & $43.27$ & G22 & $6405.652$ & $6654.709$ & $62.26$ \\
    G07        & $2575.672$ & $2823.988$ & $62.08$ & G23 & $6654.709$ & $6893.880$ & $59.79$ \\
    G08        & $2823.988$ & $3073.000$ & $62.25$ & G24 & $6893.880$ & $7145.738$ & $62.96$ \\
    G09        & $3073.000$ & $3313.018$ & $60.00$ & G25 & $7145.738$ & $7447.699$ & $75.49$ \\
    G10        & $3313.018$ & $3570.457$ & $64.36$ & G26 & $7449.454$ & $7699.653$ & $62.55$ \\
    G11        & $3570.457$ & $3817.942$ & $61.87$ & G27 & $7699.653$ & $7947.310$ & $61.91$ \\
    G12        & $3817.942$ & $4112.463$ & $73.63$ & G28 & $7947.310$ & $8198.899$ & $62.90$ \\
    G13        & $4180.000$ & $4427.466$ & $61.87$ & G29 & $8198.899$ & $8345.813$ & $36.73$ \\
    G14        & $4427.466$ & $4678.395$ & $62.73$ & G30 & $8361.010$ & $8606.727$ & $61.43$ \\
    G15        & $4678.395$ & $4928.533$ & $62.53$ & G31 & $8606.727$ & $8859.008$ & $63.07$ \\
    G16        & $4928.533$ & $5180.210$ & $62.92$ & G32 & $8859.008$ & $9100.296$ & $60.32$ \\
    \bottomrule
  \end{tabular*}
  \tabnotes{0.88\textwidth}{\textbf{Note.} We derived the granule boundaries from Figure~B.3 of \citet{Hernandez2026}.
    We assign each transit to a granule using its spacecraft reception time in \obmt.
    Each interval includes its start and excludes its end. One \obmt\ revolution corresponds to $6\,\mathrm{hr}$.
    \tnm{a}Both templates cover G02--G32. We apply no correction during G01 or in the gaps between granules.}
\end{table}

\begin{table}[!ht]
  \caption{Effect of Requiring Zero Astrometric Excess Noise on Single-Star Selection}
  \label{tab:app_excess_noise}
  \centering
  \scriptsize
  \renewcommand{\arraystretch}{0.82}
  \setlength{\tabcolsep}{5pt}
  \begin{tabular*}{0.88\textwidth}{@{\extracolsep{\fill}}llcccc@{}}
    \toprule
    Sample & $G$ Range & \multicolumn{2}{c}{Reference Sample} & \multicolumn{2}{c}{After Requiring Zero Excess Noise} \\
    \cmidrule(lr){3-4}\cmidrule(lr){5-6}
     & (mag) & $N$ & Median $\gof$ (5p, 6p) & $N$ Retained (\%) & Median $\gof$ (5p, 6p) \\
    \midrule
    M~dwarfs ($\nueff < 1.32\,\ums$) & $[13, 14.5)$ & $132$ & $5.66,\,4.01$ & $31$ ($23\%$) & $3.64,\,2.64$ \\
    M~dwarfs ($\nueff < 1.32\,\ums$) & $[13, 16]$ & $791$ & $2.70,\,1.97$ & $518$ ($65\%$) & $2.22,\,1.54$ \\
    Extreme-blue stars ($\nueff > 1.82\,\ums$) & $[13, 14.5)$ & $50$ & $5.69,\,4.13$ & $18$ ($36\%$) & $5.87,\,4.13$ \\
    Extreme-blue stars ($\nueff > 1.82\,\ums$) & $[13, 16]$ & $356$ & $3.00,\,2.21$ & $191$ ($54\%$) & $2.55,\,1.78$ \\
    Mid-color controls ($\nueff \in [1.50, 1.56]\,\ums$) & $[13, 14.5)$ & $261$ & $0.56,\,0.51$ & $225$ ($86\%$) & $0.41,\,0.40$ \\
    Mid-color controls ($\nueff \in [1.50, 1.56]\,\ums$) & $[13, 16]$ & $718$ & $0.64,\,0.64$ & $603$ ($84\%$) & $0.49,\,0.47$ \\
    \bottomrule
  \end{tabular*}
  \tabnotes{0.88\textwidth}{\textbf{Note.} The reference sample consists of candidate single stars from several fields.
    All extreme-blue stars in this comparison lie toward the Magellanic Clouds.
    Most stars in the reference sample had already been selected for low excess noise ($\le 0.05\,\mas$).
    Percentages give the fraction of stars in each row with zero reported excess noise.
    Here $G$ is the median epoch magnitude. We required $\mg > 7.5$ for M~dwarfs.
    All stars have $\tuwe \le 1.15$ ($\le 1.25$ for $\nueff \ge 1.70\,\ums$) and a standard deviation below $0.28\,\mas$ in the five-parameter residuals.
    Each pair of $\gof$ medians compares our five-parameter fit (5p) with a fit that adds one free color term (6p).}
\end{table}

To isolate the contribution of the focal-plane terms, we compared the full five-term Template in Equation~(\ref{eq:template}) against two nested reduced (ablation) models.
The three-term ablation model includes an intercept, a linear trend in phase $\tilde{\tau}$, and a color term in $\Delta\nueff$.
The four-term ablation model adds the CCD row coordinate $x$, and the full Template also includes the AF1 reference pixel coordinate $z$.

Within each calibration sample, we grouped HEALPix L4 cells into five sky folds and divided each granule into five equal intervals of phase $\tau$.
In each of the 25 cross-validation rounds, we recalibrated the models after excluding all stars in one fold and all transits in one phase interval across every granule.
All three nested models used the same observations, clipping masks, weights, and ridge penalties on shared terms.
For each star in the withheld fold, we used the other four phase intervals to fit its five astrometric parameters and predict its positions in the withheld interval.
In the separate test shown in Figure~\ref{fig:holdout_color}, we applied fixed templates to stars in sky regions reserved for validation.

The three-term ablation model accounted for $97.5\%$ of the total reduction in held-out $\chi^2$ from Raw to Template for M~dwarfs and $93.6\%$ for extreme-blue stars (Table~\ref{tab:app_ablation}).
Both focal-plane terms yielded modest additional gains.
The AF1 pixel term had a larger effect on extreme-blue stars, reducing $\chi^2$ in $28$ of the $31$ granules.
We therefore retained all five terms for both populations and calibrated their coefficients separately.

\begin{table}[!ht]
  \caption{Contribution of Focal-Plane Terms to the Chromaticity Correction}
  \label{tab:app_ablation}
  \centering
  \scriptsize
  \renewcommand{\arraystretch}{0.84}
  \setlength{\tabcolsep}{2.0pt}
  \begin{tabular*}{\textwidth}{@{\extracolsep{\fill}}l r r r r c@{}}
    \toprule
    Comparison & Stars Improved & Median $\Delta\mathrm{rms}$ & Relative $\chi^2$ Reduction\tnm{a} & Share of Total Gain\tnm{b} & Granules \\
     & ($N$, \%) & ($\uas$) & (\%) [$95\%$ CI] & (\%) & Improved \\
    \midrule
    \multicolumn{6}{@{}l}{\emph{M-dwarf calibration sample ($N = 6{,}723$ stars, $539{,}753$ ungated WC1 transits, $192$ L2 cells)}} \\
    Raw $\to$ Three-term ablation ($1,\tilde{\tau},\Delta\nueff$) & $6{,}292$ ($93.6\%$) & $+18.12$ & $40.01\ [14.64, 55.91]$ & $97.54$ & $31/31$ \\
    Three-term ablation $\to$ Four-term ablation ($+x$) & $4{,}274$ ($63.6\%$) & $+0.48$  & $1.53\ [0.36, 2.78]$    & $2.24$  & $28/31$ \\
    Four-term ablation $\to$ Template ($+z$) & $3{,}723$ ($55.4\%$) & $+0.07$  & $0.15\ [0.02, 0.28]$    & $0.22$  & $22/31$ \\
    Static $\to$ Template                           & $6{,}110$ ($90.9\%$) & $+13.70$ & $32.38\ [21.25, 42.58]$ & \nodata & $31/31$ \\
    Raw $\to$ Template                              & $6{,}291$ ($93.6\%$) & $+18.87$ & $41.02\ [16.40, 56.45]$ & $100.00$& $31/31$ \\
    \midrule
    \multicolumn{6}{@{}l}{\emph{Extreme-blue calibration sample ($N = 4{,}050$ stars, $317{,}278$ ungated WC1 transits, $190$ L2 cells)}} \\
    Raw $\to$ Three-term ablation ($1,\tilde{\tau},\Delta\nueff$) & $3{,}810$ ($94.1\%$) & $+11.76$ & $27.33\ [10.72, 41.58]$ & $93.56$ & $27/31$ \\
    Three-term ablation $\to$ Four-term ablation ($+x$) & $2{,}634$ ($65.0\%$) & $+0.66$  & $1.75\ [0.77, 2.88]$    & $4.34$  & $28/31$ \\
    Four-term ablation $\to$ Template ($+z$) & $2{,}609$ ($64.4\%$) & $+0.42$  & $0.86\ [0.54, 1.21]$    & $2.10$  & $28/31$ \\
    Static $\to$ Template                           & $3{,}574$ ($88.2\%$) & $+7.87$  & $19.64\ [13.82, 26.48]$ & \nodata & $30/31$ \\
    Raw $\to$ Template                              & $3{,}821$ ($94.3\%$) & $+12.85$ & $29.21\ [13.46, 42.83]$ & $100.00$& $27/31$ \\
    \bottomrule
  \end{tabular*}
  \tabnotes{\textwidth}{\textbf{Note.} Each eligible transit contributed once to the comparison. The counts here are before clipping, whereas Table~\ref{tab:domain_config} reports the transits retained for calibration.
    For $A\to B$, a star improves if its unweighted rms prediction error decreases ($\Delta\mathrm{rms}=\mathrm{rms}_A-\mathrm{rms}_B>0$).
    We computed $\chi^2$ using the formal transit uncertainties. A granule improves if its $\chi^2$ summed over both fields of view decreases.
    Each step still reduced the total $\chi^2$ when we excluded G04 from scoring or restricted the blue comparison to the $3{,}365$ stars without a Magellanic Cloud membership flag.
    \tnm{a}The relative reduction is $100(\chi^2_A-\chi^2_B)/\chi^2_A$. Pointwise $95\%$ confidence intervals use $10{,}000$ bootstrap draws that jointly resample HEALPix L2 sky cells and circular time blocks of four consecutive granules.
    \tnm{b}The share of the total gain is $100(\chi^2_A-\chi^2_B)/(\chi^2_{\mathrm{Raw}}-\chi^2_{\mathrm{Template}})$ and depends on the order in which terms are added. Omitted for Static, which is non-nested.}
\end{table}